%% file: example_paper.tex
\documentclass{article}

\usepackage{microtype}
\usepackage{graphicx}
\usepackage{subcaption}
\usepackage{booktabs}
\usepackage{hyperref}

\usepackage[preprint]{icml2026}

\usepackage{amsmath}
\usepackage{amssymb}
\usepackage{mathtools}
\usepackage{amsthm}
\usepackage[capitalize,noabbrev]{cleveref}
\usepackage{xcolor}
\usepackage{pifont}
\usepackage{placeins}

\makeatletter\g@addto@macro\normalsize{\setlength\abovedisplayskip{4pt plus 2pt minus 2pt}\setlength\belowdisplayskip{4pt plus 2pt minus 2pt}\setlength\abovedisplayshortskip{2pt plus 1pt}\setlength\belowdisplayshortskip{2pt plus 1pt}}\makeatother

\newcommand{\cmark}{\ding{51}}
\newcommand{\xmark}{\ding{55}}

\newcommand{\sys}{SciProgramBench}
\providecommand{\ph}[1]{\textcolor{red}{[#1]}}

\newcount\DraftStatus  %
\newcommand{\nbc}[3]{\ifnum\DraftStatus=1
	{\colorbox{#3}{\bfseries\sffamily\scriptsize\textcolor{white}{#1}}}
	{\textcolor{#3}{\sf\small$\blacktriangleright$\emph{#2}$\blacktriangleleft$}}
\fi}

\newcommand{\draftnote}[2]{\ifnum\DraftStatus=1
	\marginpar{
		\tiny\raggedright
		\hbadness=10000
		\def\baselinestretch{0.8}
		\textcolor{#1}{\textsf{\hspace{0pt}#2}}}
\fi}

\definecolor{todocolor}{rgb}{0.9,0.1,0.1} %
\definecolor{greencolor}{rgb}{0.1,0.6,0.1} %
\definecolor{bluecolor}{rgb}{0.1,0.1,0.9} %
\definecolor{orangecolor}{rgb}{0.9,0.5,0.1} %
\definecolor{purplecolor}{rgb}{0.5,0.1,0.9} %
\definecolor{cyancolor}{rgb}{0.1,0.8,0.8} %
\definecolor{magentacolor}{rgb}{0.9,0.1,0.5} %

\input{generated/numbers}

\icmltitlerunning{SciProgramBench: Can Coding Agents Rebuild Scientific Software from Scratch?}

\begin{document}
\raggedbottom %

\twocolumn[
  \icmltitle{\sys: Can Coding Agents Rebuild Scientific Software from Scratch?}

  \icmlsetsymbol{equal}{*}
  \icmlsetsymbol{advise}{\dag}

  \begin{icmlauthorlist}
    \icmlauthor{Yuyang Wu}{equal,cmu}
    \icmlauthor{Qiyao Xue}{equal,unc}
    \icmlauthor{Zhaoyang Chu}{equal,ucl}
    \icmlauthor{Yueqi Song}{cmu}
    \icmlauthor{Yue Huang}{und}
    \icmlauthor{Xujian Wang}{cmu,pitt}
    \icmlauthor{Weichen Liu}{pitt}
    \icmlauthor{Guanxing Lu}{cmu}
    \icmlauthor{Filipp Nikitin}{cmu}
    \icmlauthor{Runtian Gao}{cmu}
    \icmlauthor{Sihan Chen}{cmu}
    \icmlauthor{Yuhsiang Wang}{cmu}
    \icmlauthor{Shaoning Hsu}{cmu}
    \icmlauthor{Jingping Nie}{unc}
    \icmlauthor{Xiangliang Zhang}{advise,und}
    \icmlauthor{Graham Neubig}{advise,cmu}
    \icmlauthor{Olexandr Isayev}{advise,cmu}
  \end{icmlauthorlist}

  \icmlaffiliation{cmu}{Carnegie Mellon University}
  \icmlaffiliation{unc}{University of North Carolina at Chapel Hill}
  \icmlaffiliation{ucl}{University College London}
  \icmlaffiliation{und}{University of Notre Dame}
  \icmlaffiliation{pitt}{University of Pittsburgh}
  \icmlcorrespondingauthor{Xiangliang Zhang}{xzhang33@nd.edu}
  \icmlcorrespondingauthor{Graham Neubig}{gneubig@cs.cmu.edu}
  \icmlcorrespondingauthor{Olexandr Isayev}{olexandr@cmu.edu}

  \vskip 0.06in
  {\centering\small
    \textsuperscript{1}Carnegie Mellon University\quad
    \textsuperscript{2}University of North Carolina at Chapel Hill\quad
    \textsuperscript{3}University College London\par
    \textsuperscript{4}University of Notre Dame\quad
    \textsuperscript{5}University of Pittsburgh\par}

  \icmlkeywords{benchmark, coding agents, scientific software, software reconstruction}

  \vskip 0.3in
]

\makeatletter
\renewcommand{\printAffiliationsAndNotice}[1]{\global\icml@noticeprintedtrue%
  {\let\thefootnote\relax\footnotetext{\hspace*{-\footnotesep}#1.%
  \ifdefined\icmlcorrespondingauthor@text{ }Correspondence to: \icmlcorrespondingauthor@text.\fi
  \ \\ \Notice@String}}}
\makeatother
\printAffiliationsAndNotice{\icmlEqualContribution \textsuperscript{\dag}Equal advising}

\begin{abstract}
\input{sections/abstract}
\end{abstract}

\input{sections/intro}

\input{sections/related}

\input{sections/benchmark}
\input{sections/experiments}
\input{sections/results}

\input{sections/analysis}

\input{sections/conclusion}

\FloatBarrier
\section*{Impact Statement}
This work measures whether coding agents can rebuild scientific software, and its main result is a warning. Rebuilt
products run and look plausible while returning wrong scientific values, so researchers should not adopt an
agent-built scientific tool because it runs, and \sys{} offers a way to check such a tool before it enters a study.
Rebuilding existing products also raises questions of licensing. Agents work offline from public documentation, the
oracle runs the original only as an executable, and no source code of a product is given to the agent. We release each
product only as far as its licence allows, and since UCSF ChimeraX cannot be redistributed, we release only its grader
and results. The rebuilds produced in our experiments serve evaluation and are not meant to replace the validated
originals.

\bibliography{refs}
\bibliographystyle{icml2026}

\newpage
\appendix
\onecolumn
\input{sections/appendix}

\input{sections/limitations}

\end{document}

%% file: generated/numbers.tex
\newcommand{\nProducts}{25}
\newcommand{\nLeaves}{1,886}
\newcommand{\nCases}{32,708}
\newcommand{\nProgLeaves}{444}
\newcommand{\nSciLeaves}{1,442}
\newcommand{\nProgCases}{6,072}
\newcommand{\nSciCases}{26,636}
\newcommand{\nNativeSciCases}{21,811}
\newcommand{\nIndepCases}{4,825}
\newcommand{\nRecordedCases}{37,994}
\newcommand{\nNonrepCases}{63}
\newcommand{\nNativeFailCases}{63}
\newcommand{\nDefectCases}{33}
\newcommand{\nOutsideCoreCases}{5,127}
\newcommand{\nCLIProducts}{10}
\newcommand{\nPyProducts}{7}
\newcommand{\nGUIProducts}{8}
\newcommand{\nGenProducts}{6}
\newcommand{\nChemProducts}{8}
\newcommand{\nCrystProducts}{5}
\newcommand{\nSpecProducts}{4}
\newcommand{\nElecProducts}{1}
\newcommand{\nMicProducts}{1}
\newcommand{\nModels}{15}
\newcommand{\nHarnesses}{5}

%% file: sections/abstract.tex
\providecommand{\ph}[1]{\textcolor{red}{[#1]}}
Scientific research rests on software, and coding agents are beginning to write it. Existing benchmarks test isolated functions, scripts, or patches, or they ask for whole programs and check only that the code builds, runs, and matches its interface. For scientific software this is not enough, because a program can run and still return plausible but wrong scientific values. We introduce \sys{}, in which an agent rebuilds one of \nProducts{} real scientific products from six domains, each a command-line tool, a Python library, or a desktop GUI application. Each run starts from an empty repository and the public documentation, with optional execute-only access to the original. The original release serves as an executable reference, so \nCases{} hidden cases over \nLeaves{} capabilities grade program behavior and scientific correctness separately without an LLM judge. Of these cases, \nIndepCases{} check science against independent truth. Across \nModels{} models with access to the original, the strongest agent, Claude Opus~5.5, passes 62.8\% of cases, and GPT-6 Astra passes 59.0\%. As an indicative comparison under different settings, Astra passes 87.7\% on the general-purpose programs of ProgramBench. Of the science cases that Opus answers, 16.7\% are wrong, and no product is rebuilt in full.

%% file: sections/intro.tex
\providecommand{\ph}[1]{\textcolor{red}{[#1]}}
\section{Introduction}
\label{sec:intro}

{\raggedleft\textit{``What I cannot create, I do not understand.''}\\[1pt]{\small Richard Feynman, 1988}\par}\vspace{2pt}

Scientific software operationalizes domain knowledge into executable form. Sequence aligners, cheminformatics toolkits, and crystallographic packages codify specialized models, numerical conventions, and algorithmic assumptions, and several of the most cited papers in science describe such tools~\citep{vannoorden2014top100}. Answering domain questions or invoking existing APIs provides only weak evidence of scientific understanding. Rebuilding scientific software from scratch offers a stricter test, because it requires translating abstract domain principles into a complete, working implementation. Recent advances in coding agents make attempting such full-scale reconstructions feasible. These systems have progressed from function-level synthesis~\citep{chen2021evaluating,austin2021program} and repository-level issue resolution~\citep{jimenez2023swe} to whole-program generation~\citep{zhao2025commit0,yang2026programbench,adamczewski2026mirrorcode} and automated experiment execution~\citep{lu2024aiscientist,boiko2023autonomous}. Yet syntactic validity and runtime completion do not guarantee scientific fidelity~\citep{chang2006retraction,merali2010error,bhandarineupane2019leptazolines,rawat2026plausiblebutwrong}. Current agents frequently produce plausible code that passes basic execution tests while violating subtle physical constraints, boundary conditions, or numerical invariants~\citep{rawat2026plausiblebutwrong}. Judging a scientific rebuild therefore requires disentangling program-side behavior from science-side correctness.

\begin{figure*}[t]
\centering
\includegraphics[width=0.83\textwidth]{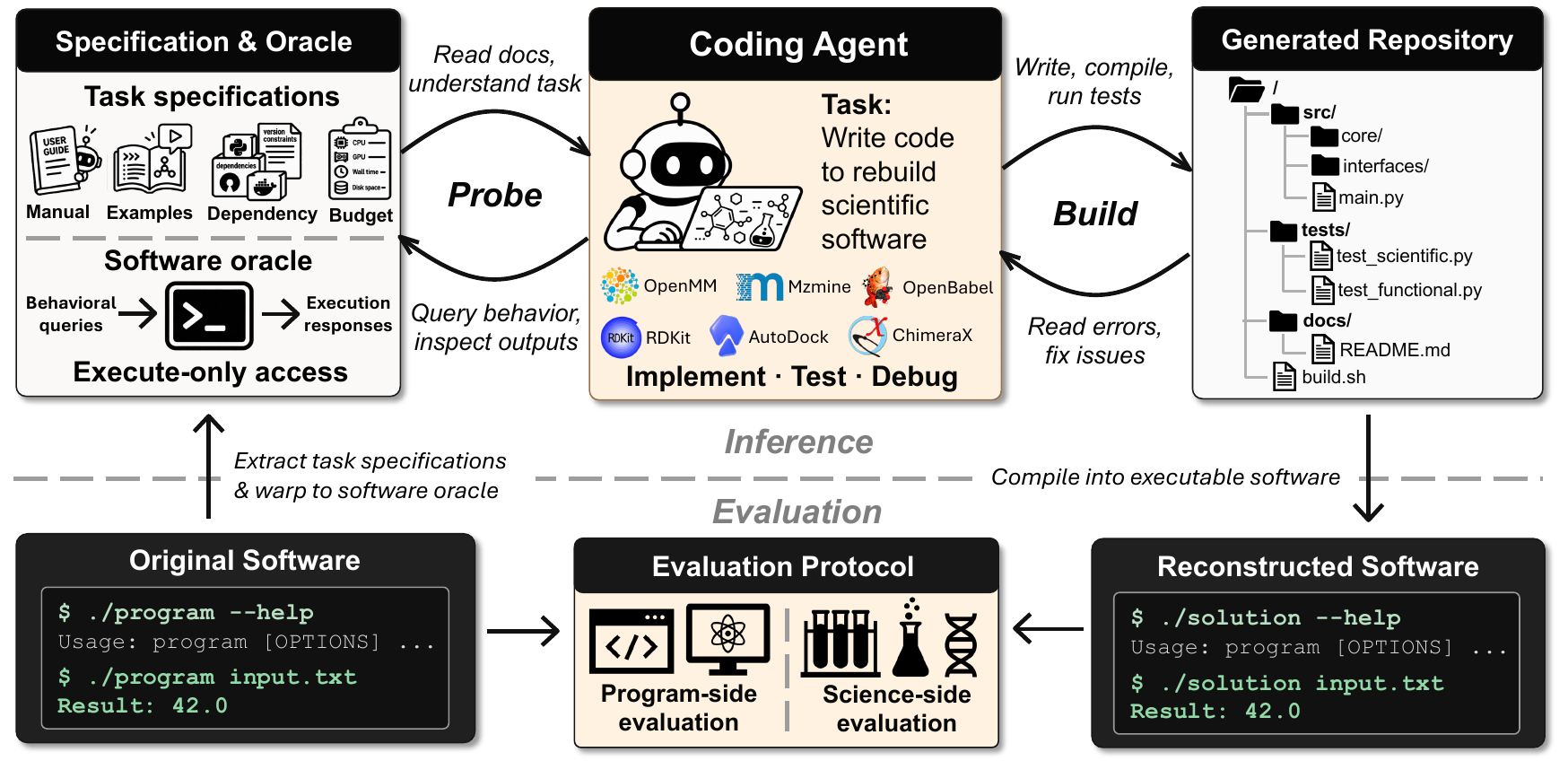}
\caption{\textbf{\sys{}} evaluates whether agents can rebuild scientific software from scratch. Given a task specification and optional execute-only access to the original software as an oracle, an agent must produce source code that reproduces the original software. Rebuilt products are graded separately on program-side behavior and science-side correctness.}
\label{fig:figure1}
\end{figure*}

Despite this dual requirement, existing benchmarks fail to evaluate end-to-end scientific software reconstruction. Scientific coding benchmarks mostly assess isolated functions, repository modifications, or research workflows~\citep{tian2024scicode,xu2026swebenchscience,duston2025ainsteinbench,starace2025paperbench,siegel2024corebench,wang2026naturebench,chen2025scienceagentbench,terminalbenchscienceteam2026terminalbenchscience,fa2026bioagentbench,huang2026scilawsbench}, whereas whole-program coding benchmarks verify software functionality without checking scientific validity~\citep{zhao2025commit0,yang2026programbench,adamczewski2026mirrorcode}. Rebuilding established scientific software resolves this evaluation bottleneck, as the original release can be served as an executable oracle that enables automated, ground-truth-free grading across both scientific and program dimensions.

Building on this insight, we introduce \sys{}, a benchmark that evaluates agents on reconstructing whole scientific software products from scratch, as illustrated in \cref{fig:figure1}. \sys{} spans \nProducts{} products across six scientific domains, comprising \nCLIProducts{} command-line tools, \nPyProducts{} Python libraries, and \nGUIProducts{} desktop applications. Starting from an empty repository and public documentation, an agent rebuilds each product under fixed time and step budgets, either blindly or with execute-only access to the original binary. To disentangle software engineering from domain accuracy, each product is decomposed into a capability tree of \nLeaves{} leaves and \nCases{} test cases, where leaves are partitioned into \emph{program-side} checks on interfaces, formats, errors, and state, and \emph{science-side} checks on underlying algorithms and numerical computations.
\looseness=-1

We evaluate \nModels{} models in \nHarnesses{} agent harnesses and find that rebuilds run much of a product yet return wrong scientific values. Even with oracle access, Claude Opus~5.5 passes 62.8\% of cases and GPT-6 Astra 59.0\%, against 87.7\% for Astra on the general-purpose programs of ProgramBench~\citep{yang2026programbench}, although the two benchmarks differ in reasoning effort and compute. Among answered science-side cases, 16.7\% for Opus and 26.3\% for Astra are wrong, and no product is rebuilt in full. Nemotron models declare completion in 81 of their 84 self-ended runs, which pass a median of 0.7\% of cases. On 217 public scientific tasks, replacing the originals with the best rebuilds cuts correct answers from 201 to 157 and raises silent wrong answers from 9 to 38.

This work makes three contributions.
\begin{itemize}\setlength{\itemsep}{1pt}\setlength{\parskip}{0pt}\setlength{\parsep}{0pt}
    \item We introduce \sys{}, a benchmark for rebuilding whole scientific software products across command-line, Python, and graphical interfaces.
    
    \item We develop a capability-based grading framework that separates program-side functionality from science-side correctness and checks outputs against the original release and independent truth.
    
    \item We evaluate \nModels{} models with and without oracle access and document silent wrong answers, claims that unfinished rebuilds are complete, and downstream failures.
\end{itemize}

%% file: sections/related.tex
\section{Related Work}
\label{sec:related}

\subsection{Coding agents and scientific software reconstruction}

Coding benchmarks have grown in scope, from generating individual functions and solving programming problems~\citep{chen2021evaluating,austin2021program,hendrycks2021measuring,lai2023ds,jain2025livecodebench,zhuo2025bigcodebench,liu2023your} to resolving repository issues~\citep{jimenez2023swe} and implementing complete programs. Commit0~\citep{zhao2025commit0} evaluates library implementation from partially specified repositories, while MirrorCode~\citep{adamczewski2026mirrorcode} and ProgramBench~\citep{yang2026programbench} assess rebuilding programs without source code by running a reference and testing behavior.
\looseness=-1

A parallel line of research evaluates scientific coding and research agents. SciCode~\citep{tian2024scicode} evaluates scientific code generation through expert-designed computational problems, while SWE-bench Science~\citep{xu2026swebenchscience} and AInsteinBench~\citep{duston2025ainsteinbench} examine modifications to existing scientific repositories. Other benchmarks assess experimental reproduction~\citep{starace2025paperbench,siegel2024corebench}, scientific problem solving~\citep{wang2026naturebench,huang2026scilawsbench}, and computational workflows with scientific tools and simulations~\citep{chen2025scienceagentbench,terminalbenchscienceteam2026terminalbenchscience,fa2026bioagentbench,kumar2026mdgym}. Related systems investigate scientific discovery and research automation through existing tools~\citep{jansen2024discoveryworld,m2024augmenting,boiko2023autonomous,lu2024aiscientist}, while application-use benchmarks evaluate agents operating software through graphical or command-line interfaces~\citep{xie2024osworld,rawles2025androidworld,ai2026prosoftarena,zou2026labosbench,dai2026osworldscience,wu2026mattoolbench}. None of these studies has an agent build a complete scientific software product. \sys{} asks agents to rebuild such products from scratch and grades both program behavior and scientific correctness.
\looseness=-1

\subsection{Scientific software evaluation}

Evaluating scientific software means checking whether a program meets its functional requirements and whether its underlying computations are scientifically correct. Conventional software tests verify interfaces, execution behavior, and output formats, yet passing them does not imply correct scientific results. Even comparison against a reference implementation can fall short because the reference may have quirks of its own or scientific errors. The oracle problem compounds this difficulty, since correct outputs for complex scientific computations are hard to establish independently~\citep{barr2015oracle}. Prior work addresses these limitations through differential testing across implementations~\citep{mckeeman1998differential}, independently written second implementations known as pseudo-oracles~\citep{weyuker1982nontestable}, and metamorphic testing based on expected relationships between inputs and outputs~\citep{chen2018metamorphic}. Recent work also uses targeted testing to find where generated programs behave differently~\citep{allamanis2025disproving}.
\looseness=-1

\sys{} draws on these techniques. It separates program-side functionality from science-side correctness. It combines differential testing against the original release with independent scientific checks based on closed-form solutions, independent implementations, published tables, invariants, and metamorphic relations (\cref{sec:construction}).

%% file: sections/benchmark.tex
\providecommand{\ph}[1]{\textcolor{red}{[#1]}}
\section{\sys{}: A Benchmark for Rebuilding Scientific Software from Scratch}
\label{sec:benchmark}

\begin{figure*}[t]
\centering
\includegraphics[width=0.94\textwidth]{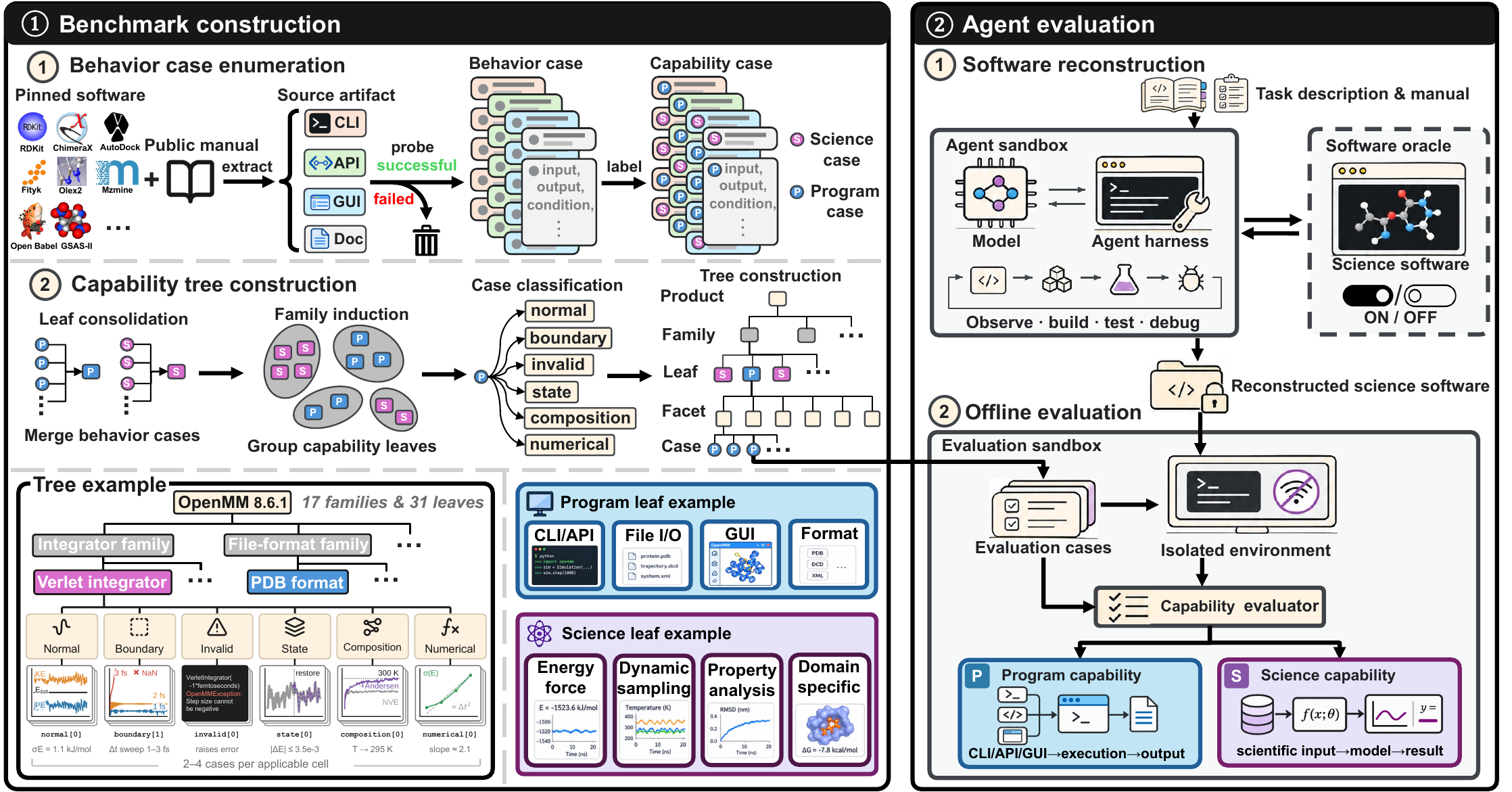}
\caption{Overview of \sys{}. (1) Each pinned release and its manual yield behavior cases and a capability tree. (2) The agent rebuilds the product in a sandbox, with or without the oracle, and the rebuild is graded offline on hidden cases.}
\label{fig:overview}
\end{figure*}

\subsection{Task Formulation}
\label{sec:task}

Each task asks the agent to rebuild a pinned release, meaning one fixed version, of a command-line, Python, or GUI scientific product from an empty repository. The agent receives its public documentation and a task specification that fixes the evaluated commands, function signatures, and GUI elements. Reusing source code, binaries, or compiled libraries from the original is banned. As in ProgramBench~\citep{yang2026programbench}, a run has 6 hours and 1,000 steps.
\looseness=-1

We evaluate agents under two settings. In the \emph{documentation-only} setting, the agent uses only the specification and public documentation. In the \emph{oracle-assisted} setting, the agent can also query the original release as a black-box oracle without source-code access. Each run has a product-specific budget of 2,000, 3,000, or 4,000 oracle queries, counted apart from agent steps, and for GUI applications the oracle supports interactive execution.
\looseness=-1

\subsection{Benchmark Construction}
\label{sec:construction}

We build \sys{} in the two steps shown in the left panel of \cref{fig:overview}.

\paragraph{Behavior case enumeration.}
\label{sec:differential}
We select repeatable, redistributable products with enough features for a multi-level capability tree (\cref{app:products}). From each pinned release and its public documentation, we extract all documented features of its evaluated profile. Every omitted feature is recorded with its reason (\cref{app:scope}).
\looseness=-1

We probe each feature on the original release. Exact outputs on realistic inputs are unknown without running the software~\citep{barr2015oracle}, so \sys{} uses differential testing~\citep{mckeeman1998differential}. A successful probe becomes a behavior case with an input, an output, and a condition, and a failed probe is discarded. Outputs can differ across runs and seeds. Deterministic cases must therefore repeat over two runs, and randomized products use tolerance ranges fitted across seeds, called seed envelopes. The \nNonrepCases{} cases that do not repeat are dropped.
\looseness=-1

Matching the original release does not show scientific correctness. We therefore add \nIndepCases{} cases checked against independent truth from closed-form solutions, other implementations, published tables, invariants, or metamorphic relations~\citep{chen2018metamorphic}. The original release can also contain bugs, so we compare it with independent implementations and move confirmed bugs into a defect tier. Each case is labeled a \emph{program case} or a \emph{science case}, and the two sets are disjoint. Cases are never chosen or removed based on agent results.
\looseness=-1

\paragraph{Capability tree construction.}
We merge related behavior cases into capability leaves and group the leaves into families. Each leaf is labeled \emph{program side} or \emph{science side} from its cases. In OpenMM 8.6.1, for example, the Verlet integrator is a science-side leaf and the PDB format is a program-side leaf. Every case is classified into one of six facets, namely normal use, boundaries, invalid input, state, composition, and numerical contracts. Each leaf has 2 or more scored cases per applicable facet. These levels form the capability tree of product, family, leaf, facet, and case. Open Babel~3.1.1 yields 233 leaves from its command-line programs, the 273 plugins that the release lists, and its Python API. Each grader is frozen after qualification. It confirms that the original passes all eligible cases, an empty rebuild scores zero, and broken variants fail (\cref{app:construction,app:qualification}).
\looseness=-1

\subsection{Statistics}
\label{sec:stats}
\sys{} spans \nProducts{} scientific software products and \nLeaves{} capability leaves across \nGenProducts{} genomics, \nChemProducts{} chemistry, \nCrystProducts{} crystallography, \nSpecProducts{} spectroscopy, \nElecProducts{} electronics, and \nMicProducts{} microscopy products (\cref{app:products}). They include \nCLIProducts{} command-line tools, \nPyProducts{} Python libraries, and \nGUIProducts{} desktop GUI applications. Of \nRecordedCases{} recorded cases, \nCases{} are scored, with \nProgCases{} on the program side and \nSciCases{} on the science side. Of the science cases, \nNativeSciCases{} are graded against the original release and \nIndepCases{} are checked against independent truth. Among the remaining cases, \nNonrepCases{} are dropped as non-repeatable, \nNativeFailCases{} crash or time out on the original release, \nDefectCases{} form the defect tier, and \nOutsideCoreCases{} fall outside the scored leaves. New products can be added in the same way.

\subsection{Comparison with Existing Benchmarks}
\label{sec:features}
\begin{table}[t]
\centering
\small
\setlength{\tabcolsep}{3pt}
\providecommand{\pmark}{$\circ$}
\caption{\sys{} and related coding benchmarks. Sci., scientific targets. Ref., the original can be executed while building. Split, program and science are scored separately. Indep., science is checked against independent truth. \pmark{} means in part.}
\label{tab:compare}
\resizebox{\linewidth}{!}{%
\begin{tabular}{llccccc}
\toprule
Benchmark & Agent builds & Sci. & Interface & Ref. & Split & Indep. \\
\midrule
Commit0 & library from stubs & few & library & \xmark & \xmark & \xmark \\
ProgramBench & program from scratch & few & CLI & \cmark & \xmark & \xmark \\
MirrorCode & program from scratch & few & CLI & \cmark & \xmark & \xmark \\
\midrule
SciCode & function & \cmark & function & \xmark & \xmark & \pmark \\
ScienceAgentBench & analysis script & \cmark & script & \xmark & \xmark & \xmark \\
Terminal-Bench-Science & analysis or solver & \cmark & terminal & \xmark & \xmark & \cmark \\
NatureBench & method from scratch & \cmark & script & \xmark & \xmark & \cmark \\
SWE-bench Science & repository patch & \cmark & repository & \xmark & \xmark & \pmark \\
\midrule
\sys{} & product from scratch & \cmark & CLI, library, GUI & \cmark & \cmark & \cmark \\
\bottomrule
\end{tabular}}
\end{table}
Program reconstruction benchmarks
offer a running reference but have few scientific targets and score program behavior alone (\cref{tab:compare}). Scientific coding benchmarks ask for a function, script, analysis, or patch and offer no running reference. Only \sys{} asks for a complete scientific
product, scores program and science separately, and checks science against independent truth. Application use
benchmarks~\citep{dai2026osworldscience,ai2026prosoftarena} run installed software and are not listed.

\section{Evaluation Protocol}
\label{sec:protocol}
\subsection{Rebuild and Evaluation Environment}
\label{sec:environment}
The environment (\cref{fig:overview}, right) follows OSWorld~\citep{xie2024osworld,dai2026osworldscience} for GUI products and Terminal-Bench~\citep{terminalbenchscienceteam2026terminalbenchscience} for command-line products. The agent rebuilds the product in an offline container. A proxy allows outbound traffic only to the model service, so the agent cannot install packages or fetch the original source (\cref{app:environment}). The oracle runs in isolation with binaries the agent cannot read, and on 14 products its queries go to a tamper-evident audit log (\cref{app:oracle}). At run end, the workspace is fixed by its file hashes, rebuilt offline without the oracle, and graded on hidden cases.

\subsection{Grading and Metrics}
\label{sec:grading}
\label{sec:metrics}
Before grading, the original release is checked again on the grading machine. For each case, the grader parses outputs into words and numbers, compares them by type, and ignores formatting and whitespace. Deterministic numbers use per-field tolerances such as one unit in the last printed digit, and randomized outputs use seed envelopes. Where the manual leaves a convention open, either outcome passes. GUI cases fail when the accessibility layer cannot read them, and defect tier cases are reported separately.

From these case results, \sys{} reports two official metrics. The \emph{pass rate} is the share of a product's scored cases that pass, the same quantity as the test pass rate of ProgramBench~\citep{yang2026programbench}. The \emph{wrong-answer rate} is the share of answered science cases that return a wrong answer. A crash or a missing output counts as no answer, and format-only differences and the invalid-input facet are left out. A pass rate does not distinguish a wrong value from a missing one, and the wrong-answer rate measures the failure that propagates into scientific use. For auxiliary scores we report the program-side and science-side pass rates and two leaf-level scores. For a product with leaf set $\mathcal{L}$, let $p_\ell$ be the share of scored cases in leaf $\ell$ that pass. A leaf is covered when $p_\ell>0$ and resolved when $p_\ell=1$, which gives
\[
\text{Coverage} = \tfrac{1}{|\mathcal{L}|}\textstyle\sum_\ell \mathbf{1}[p_\ell > 0],\ 
\text{LRR} = \tfrac{1}{|\mathcal{L}|}\textstyle\sum_\ell \mathbf{1}[p_\ell = 1],
\]
where LRR is the leaf resolution rate. Scores are averages over products with 95\% bootstrap intervals, except the wrong-answer rate, which pools the answered science cases of all products. Coverage and all other scores refer to the capability tree of the benchmark, which is a subset of the complete software (\cref{app:scope}).
\looseness=-1

%% file: sections/experiments.tex
\section{Experiments}
\label{sec:experiments}

\input{generated/tab_main}
\subsection{Experimental Setup}
\label{sec:setup}

Under the task setting of \cref{sec:task} and the grading protocol of \cref{sec:protocol}, each product and model has one oracle-assisted run and one documentation-only run. Each model runs in its vendor's agent harness where one exists, and in Codex or Claude Code otherwise, as listed in \cref{tab:main}~\citep{openai2026gpt6astra, openai2026gpt61terra, anthropic2026sonnet55, google2026gemini4hydrogen, xu2026deepseek, yang2025qwen3, zeng2026glm, jhunjhunwala2026nemotron}. Agents stop on their own or when the harness ends the session (\cref{app:agents}), and every harness stops the run at the step cap from outside the model. Ablations give Astra and Sol a persistent goal on six products, which keeps them working after they would stop, and give Sol a 3,000-step cap (\cref{app:failure,sec:scaling}). Versions, reasoning effort, product coverage, and resources are in \cref{app:environment,app:agents}.
\looseness=-1

%% file: generated/tab_main.tex
\begin{table*}[t]
\centering
\small
\providecommand{\modelicon}[1]{\raisebox{-0.15em}{\includegraphics[height=1.05em]{#1}}}
\caption{\textbf{\sys{} main results.} LRR is the leaf resolution rate, Pass rate the share of scored cases that pass, and Wrong the wrong-answer rate on answered science cases (\cref{sec:metrics}), with Prog.\ and Sci.\ for the program and science sides. Values are in \% and averaged over all \nProducts{} products, except Wrong, which pools cases across products. Best results are in \textbf{bold} and second best are \underline{underlined}.}
\label{tab:main}
\setlength{\tabcolsep}{1.5pt}
\providecommand{\hc}[1]{\makebox[2.1em][c]{#1}}
\renewcommand{\arraystretch}{0.9}
\resizebox{\textwidth}{!}{%
\begin{tabular}{@{}l @{\hspace{6pt}}l @{\hspace{6pt}} ccc @{\hspace{8pt}} ccc @{\hspace{2pt}} c @{\hspace{12pt}} ccc @{\hspace{8pt}} ccc @{\hspace{2pt}} c@{}}
\toprule
 & & \multicolumn{7}{c}{With oracle} & \multicolumn{7}{c}{Without oracle} \\
\cmidrule(lr){3-9} \cmidrule(l){10-16}
 & & \multicolumn{3}{c}{LRR\,$\uparrow$} & \multicolumn{3}{c}{Pass rate\,$\uparrow$} & Wrong\,$\downarrow$ & \multicolumn{3}{c}{LRR\,$\uparrow$} & \multicolumn{3}{c}{Pass rate\,$\uparrow$} & Wrong\,$\downarrow$ \\
\cmidrule(lr){3-5} \cmidrule(lr){6-8} \cmidrule(lr){9-9} \cmidrule(lr){10-12} \cmidrule(lr){13-15} \cmidrule(l){16-16}
Models & Harness & \hc{All} & \hc{Prog.} & \hc{Sci.} & \hc{All} & \hc{Prog.} & \hc{Sci.} & Sci. & \hc{All} & \hc{Prog.} & \hc{Sci.} & \hc{All} & \hc{Prog.} & \hc{Sci.} & Sci. \\
\midrule
\multicolumn{16}{@{}l}{\textit{Closed-source}} \\
\modelicon{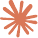}\,Claude Opus 5.5 & Claude Code & \textbf{17.6} & \textbf{17.3} & \textbf{18.2} & \textbf{62.8} & \textbf{62.8} & \textbf{62.8} & \textbf{16.7} & \textbf{6.2} & \textbf{3.2} & \textbf{7.2} & \underline{33.1} & 29.1 & \underline{34.6} & \textbf{31.3} \\
\modelicon{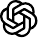}\,GPT-6 Astra & Codex & \phantom{0}\underline{9.4} & \phantom{0}5.5 & \underline{10.2} & \underline{59.0} & \underline{54.1} & \underline{60.3} & \underline{26.3} & 2.7 & 0.8 & 3.3 & \textbf{34.3} & \textbf{32.2} & \textbf{35.4} & \underline{39.9} \\
\modelicon{figures/icon-openai}\,GPT-6 Sol & Codex & \phantom{0}4.1 & \phantom{0}2.3 & \phantom{0}5.0 & 40.6 & 40.9 & 40.6 & 43.2 & 1.8 & 0.5 & 2.4 & 23.5 & 23.2 & 24.1 & 51.3 \\
\modelicon{figures/icon-claude}\,Claude Sonnet 5.5 & Claude Code & \phantom{0}7.3 & \phantom{0}\underline{6.9} & \phantom{0}7.5 & 37.9 & 38.5 & 38.3 & 29.3 & \underline{3.8} & \underline{1.4} & \underline{4.6} & 29.0 & \underline{29.9} & 29.6 & 42.1 \\
\modelicon{figures/icon-openai}\,GPT-6.1 Terra & Codex & \phantom{0}3.0 & \phantom{0}1.6 & \phantom{0}3.7 & 34.1 & 38.8 & 33.6 & 42.7 & 0.6 & 0.0 & 1.0 & 17.7 & 18.8 & 17.9 & 51.4 \\
\modelicon{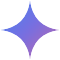}\,Gemini 4 Hydrogen & Antigravity CLI & \phantom{0}2.1 & \phantom{0}3.9 & \phantom{0}1.9 & 24.2 & 25.4 & 24.6 & 55.3 & 1.4 & 0.8 & 1.8 & 23.4 & 24.2 & 24.1 & 54.1 \\
\modelicon{figures/icon-openai}\,GPT-6 Luna & Codex & \phantom{0}0.2 & \phantom{0}0.3 & \phantom{0}0.1 & \phantom{0}7.8 & 10.8 & \phantom{0}7.1 & 74.1 & 0.3 & 0.2 & 0.4 & \phantom{0}7.4 & \phantom{0}9.5 & \phantom{0}6.9 & 82.8 \\
\modelicon{figures/icon-claude}\,Claude Haiku 5.5 & Claude Code & \phantom{0}1.5 & \phantom{0}1.6 & \phantom{0}1.5 & 22.8 & 24.3 & 22.2 & 49.6 & 0.9 & 0.3 & 1.3 & 15.0 & 15.1 & 15.2 & 56.0 \\
\modelicon{figures/icon-gemini}\,Gemini 3.8 Flash & Antigravity CLI & \phantom{0}0.7 & \phantom{0}0.8 & \phantom{0}0.7 & 14.0 & 18.7 & 13.1 & 72.9 & 0.6 & 0.3 & 0.8 & 12.0 & 14.9 & 11.8 & 72.5 \\
\midrule
\multicolumn{16}{@{}l}{\textit{Open-weight}} \\
\modelicon{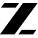}\,GLM-5.3-Flash & Claude Code & \phantom{0}0.4 & \phantom{0}0.6 & \phantom{0}0.3 & 14.2 & 19.6 & 13.1 & 67.9 & 0.7 & 0.2 & 1.0 & 12.3 & 13.1 & 12.5 & 70.7 \\
\modelicon{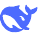}\,DeepSeek V4.1 Flash & DeepSeek Harness & \phantom{0}1.1 & \phantom{0}1.4 & \phantom{0}1.2 & 21.3 & 24.7 & 20.4 & 63.5 & 0.5 & 1.1 & 0.5 & 14.5 & 16.3 & 14.3 & 68.9 \\
\modelicon{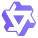}\,Qwen3.8-27B & Qwen Code & \phantom{0}0.0 & \phantom{0}0.0 & \phantom{0}0.0 & \phantom{0}1.3 & \phantom{0}2.0 & \phantom{0}1.2 & 83.7 & 0.1 & 0.7 & 0.1 & \phantom{0}2.3 & \phantom{0}3.6 & \phantom{0}2.1 & 74.7 \\
\modelicon{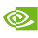}\,Nemotron 3.5 Super VL & Codex & \phantom{0}0.1 & \phantom{0}0.0 & \phantom{0}0.1 & \phantom{0}4.9 & \phantom{0}7.6 & \phantom{0}4.4 & 84.4 & 0.1 & 0.0 & 0.1 & \phantom{0}3.8 & \phantom{0}6.1 & \phantom{0}3.5 & 87.5 \\
\modelicon{figures/icon-nvidia}\,Nemotron 3.5 Lightning & Codex & \phantom{0}0.0 & \phantom{0}0.0 & \phantom{0}0.0 & \phantom{0}1.4 & \phantom{0}2.3 & \phantom{0}1.3 & 94.2 & 0.0 & 0.0 & 0.0 & \phantom{0}1.6 & \phantom{0}2.2 & \phantom{0}1.6 & 92.6 \\
\modelicon{figures/icon-openai}\,gpt-oss-120b & Codex & \phantom{0}0.0 & \phantom{0}0.0 & \phantom{0}0.0 & \phantom{0}0.9 & \phantom{0}1.6 & \phantom{0}0.7 & 96.9 & 0.0 & 0.0 & 0.0 & \phantom{0}1.5 & \phantom{0}2.1 & \phantom{0}1.3 & 97.3 \\
\bottomrule
\end{tabular}%
}
\end{table*}

%% file: sections/results.tex
\providecommand{\ph}[1]{\textcolor{red}{[#1]}}
\subsection{Experimental Results}
\label{sec:results}

\textbf{Even the strongest agents rebuild only part of a product.} With the oracle, the two best models pass about three in five cases and get a sixth or more of their answered science cases wrong (\cref{tab:main}). Both start most capability leaves but finish few. For example, Claude Opus~5.5 passes 62.8\% of cases, with a bootstrap interval of 51.6\% to 72.9\%, and gets 16.7\% of its answered science cases wrong. Although it passes at least one case on 87.4\% of leaves, it resolves only 17.6\% in full. GPT-6 Astra passes 59.0\% and resolves 9.4\% of leaves.
\looseness=-1

\textbf{Scientific software is harder to rebuild than the general-purpose programs of ProgramBench~\citep{yang2026programbench}.} The same model scores far lower on scientific programs than on general-purpose ones, and no product here is rebuilt in full. On the public ProgramBench leaderboard, for example, Astra passes 87.7\% of tests on 194 general-purpose programs and 60.0\% on the six natural-science programs (\cref{fig:programbench}). While 105 of those 200 programs are almost resolved, only two runs here, both by Opus, pass 95\% of a product's cases. Because the two benchmarks differ in harness, reasoning effort, compute, and scoring, this comparison is only indicative (\cref{app:programbench}).
\looseness=-1

\textbf{Copied source code does not explain the scores.} Because the originals are open source, we checked rebuilds for recalled code (\cref{app:contamination}). Eleven of the 14 models checked copy at most 0.14\% of lines from the original, and rebuilds with more copied lines do not score higher. For example, Opus copies the most at 4.3\% of lines, mostly in Python libraries. Even so, over the runs of Opus and Claude Sonnet~5.5, copied share and pass rate have a rank correlation of $-0.06$ with the oracle. Without its four most-copied products, Opus still resolves 18.6\% of leaves.
\looseness=-1

\textbf{Performance follows model tier within each vendor, and weaker models are also wrong more often.} A smaller model of the same vendor passes fewer cases and gets more of its science answers wrong (\cref{tab:main}). With the oracle, for example, Opus, Sonnet, and Haiku pass 62.8\%, 37.9\%, and 22.8\% of cases, while their wrong-answer rates climb from 16.7\% to 29.3\% and 49.6\%. Astra, Sol, and Luna follow the same order at 59.0\%, 40.6\%, and 7.8\%, with wrong-answer rates of 26.3\%, 43.2\%, and 74.1\%. Below Opus and Astra, Sol, Sonnet, and Terra form a second tier whose 95\% bootstrap intervals all cover 33.3\% to 42.0\%. Open-weight models trail the strongest closed ones, with DeepSeek V4.1 Flash at 21.3\%, GLM-5.3-Flash at 14.2\%, and the rest below 5\%, all with wrong-answer rates above 60\%.
\looseness=-1

\textbf{Execute-only access to the original helps a few strong agents most.} Opus, Astra, Sol, and Terra gain 16 to 30 points from the oracle, while every other model, including Sonnet, gains under 9 (\cref{tab:main}). The gain of Sonnet may be understated, because the harness ended 9 of its 25 oracle runs while subagents were still working (\cref{app:agents}). For example, Opus rises by 29.7 points as its wrong-answer rate falls from 31.3\% to 16.7\%, whereas Haiku gains 7.8 points, Gemini~4 Hydrogen 0.8, and Luna 0.4. Opus and Astra gain most on GUI applications (\cref{tab:interface}).
\looseness=-1

%% file: sections/analysis.tex
\setcounter{topnumber}{3}\setcounter{bottomnumber}{2}\setcounter{totalnumber}{5}\setcounter{dbltopnumber}{2}
\renewcommand{\topfraction}{0.9}\renewcommand{\bottomfraction}{0.6}\renewcommand{\textfraction}{0.1}
\renewcommand{\floatpagefraction}{0.75}\renewcommand{\dbltopfraction}{0.9}\renewcommand{\dblfloatpagefraction}{0.75}
\makeatletter\setlength{\@fptop}{0pt}\setlength{\@dblfptop}{0pt}\makeatother %

\section{Analysis and Findings}
\label{sec:analysis}
\subsection{Does Passing Program Checks Mean Correct Science?}
\label{sec:program-science}

\begin{figure}[tb]
\centering
\includegraphics[width=\linewidth]{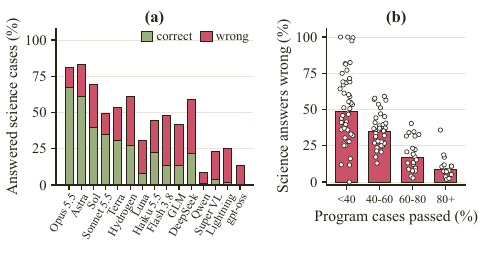}
\caption{\textbf{Program checks track scientific correctness but do not certify it.} Main setting with the oracle. (a) Share of science cases each model answers, stacked into right
and wrong answers, where Astra, Sol, and Luna are GPT-6, Terra GPT-6.1, Hydrogen Gemini~4, Flash Gemini~3.8, and Super VL and Lightning Nemotron models. (b) Share of answered science cases that are wrong against the share of program cases a rebuild passes, for the five strongest models. Bars pool the rebuilds of each range, and each dot is one rebuild.}
\label{fig:science_trust}
\end{figure}

\cref{fig:science_trust} reports how often answered science cases are wrong (a), also where the program side passes (b).

\begin{figure*}[t]
\centering
\includegraphics[width=\linewidth]{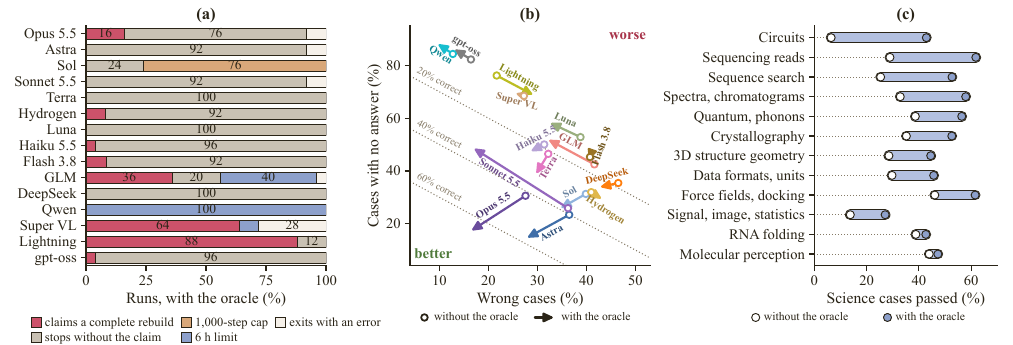}
\caption{\textbf{How runs end and how cases fail.} One run per product, main setting. (a) How the runs of each model end, with the oracle. No run that claims a complete rebuild is complete. (b) Share of wrong cases and of cases with no answer, from the setting without the oracle to the setting with it. A wrong case returns a result that differs from the reference in a value or in format. (c) Science cases passed by category without and with the oracle, pooled over Opus, Astra, Sol, and Terra.}
\label{fig:failure_overview}
\end{figure*}

\textbf{Rebuilds that run still return wrong scientific values.} Every model gets a sixth or more of its answered science cases wrong, and weaker models get more (\cref{fig:science_trust}a). When a case fails for GPT-6 Astra with the oracle, it more often returns a wrong answer than no answer, while for Claude Opus~5.5 the two are about equally common (\cref{fig:failure_overview}b). For example, Opus gets 3196 of its 19106 answered science cases wrong with the oracle, a wrong-answer rate of 16.7\% (\cref{sec:metrics}). That rate rises to 31.3\% without it (\cref{fig:silent_error}). Open-weight models with the oracle answer 8.4\% to 59.2\% of science cases and get 63.5\% to 96.9\% of those wrong.
\looseness=-1

\textbf{Program checks track scientific correctness but do not certify it.} Across the 25 products with the oracle, the two sides rise together, with a correlation of $0.73$ for Astra and $0.88$ for Opus (\cref{fig:program_vs_science}). A rebuild that passes more program cases gets fewer science answers wrong, yet wrong answers remain where the program side passes (\cref{fig:science_trust}b). For example, 16 rebuilds of the five strongest models pass at least 80\% of program cases. They still get 8.6\% of their answered science cases wrong, about one in twelve. The share is 17.2\% between 60\% and 80\% of program cases, 35.2\% between 40\% and 60\%, and 48.8\% below 40\%. Even the four rebuilds above 90\% get 5.8\% wrong, while the original passes every case outside the defect tier. Wrong answers also span domains, with Astra at 22\% to 32\% in each of the four domains with more than one product (\cref{fig:domain_science}).
\looseness=-1

\textbf{For the strongest agents, science cases are no harder than program cases.} Averaged over products with the oracle, the strongest models pass about as many science cases as program cases. Their answered science cases are wrong no more often (\cref{tab:main}, \cref{fig:truth_source}a,b). For example, Opus passes 62.8\% on both sides, and with all facets included it gets 17.0\% of answered science cases wrong against 18.0\% of answered program cases. The science average is lifted by cases checked against independent truth, which eleven of the 15 models pass more often than cases graded against the original (\cref{fig:independent_truth}a). These checks are more lenient, because they test a property of the answer, such as an invariant, while cases graded against the original compare its full output. Astra passes 76.7\% of independent-truth science cases against 53.9\% of those graded against the original. Opus gets 4.9\% of its answers wrong on the former against 20.0\% on the latter (\cref{app:science}).
\looseness=-1

\subsection{When Does Oracle Access Help Rebuilds?}
\label{sec:models}
\begin{figure}[tb]
\centering
\includegraphics[width=\linewidth]{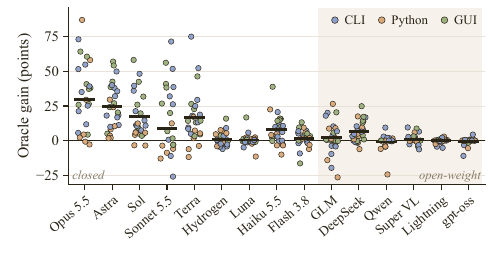}
\caption{\textbf{Where the oracle helps.} Oracle gain, the case pass rate with the oracle minus the rate without it, in percentage points, one dot per product colored by interface, with the bar at the mean over products, and open-weight models shaded.}
\label{fig:oracle_gain}
\end{figure}

\cref{fig:oracle_gain} shows how consistent the oracle gain is across products (all scores in \cref{fig:model_product_heatmap}).

\textbf{Agents that rarely query the oracle gain almost nothing from it.} Only Opus, Astra, Sol, and GPT-6.1 Terra gain more than 16 points on average, whereas the other eleven models gain at most 8.9 (\cref{sec:results}, \cref{fig:oracle_gain}). A high score without the oracle does not predict the gain. For example, Terra passes 17.7\% of cases without it and gains 16.3 points. Gemini~4 Hydrogen passes 23.4\% and gains 0.8, with a median of 72 oracle queries per run (\cref{fig:oracle_gain_extra}b).
\looseness=-1

\textbf{The oracle fills missing outputs more than it corrects wrong answers.} With the oracle, the share of cases with no answer falls for Opus, Astra, and Sol, while the share of wrong cases falls less (\cref{fig:failure_overview}b). For example, cases with no answer fall from 30.6\% to 17.2\% for Opus, and its wrong cases fall from 27.6\% to 16.4\%. Much of the drop in wrong cases comes from formatting. Wrong answers themselves fall from 20.0\% to 13.8\% of cases for Opus and from 28.0\% to 24.1\% for Astra, and stay near 30\% for Sol (\cref{fig:failure_cases}).
\looseness=-1

\textbf{Agents see mismatches with the original without resolving them.} Across 250 model and product pairs, oracle commands correlate with the rise in passed science cases at Spearman $\rho=0.23$. For the change in wrong science cases, $\rho$ is $-0.01$ (\cref{fig:oracle_mismatch}c). For example, Sol compared its output with the original 1863 times in oracle runs and saw 806 mismatches. Even so, it gets 29.9\% of all science cases wrong, against 30.8\% without the oracle (\cref{fig:oracle_mismatch}a,b). Its wrong-answer rate falls only because it answers more cases correctly. What an agent compares also matters. On Vina, Astra first matched single-atom pair scores against the oracle and returned 11 wrong science answers. Opus, by contrast, compared only the total affinity of one complex, called the remaining internal-energy gap cosmetic in its README, and returned 142 (\cref{fig:oracle_mismatch}d).
\looseness=-1

\textbf{Oracle gains depend on the science.} Pooled across Opus, Astra, Sol, and Terra, the oracle raises the science-case pass rate by 25 points or more in some categories and by under 4 points in others (\cref{fig:failure_overview}c). For example, the pass rate rises from 25.4\% to 52.7\% on sequence search but only from 44.0\% to 47.3\% on molecular perception, the assignment of bonds, aromaticity, and stereochemistry. In that category no model gains more than 8.7 points (\cref{fig:oracle_science_models}a). A large gain can also come mostly from formatting. Circuit cases rise from 6.4\% to 42.9\%, and without the oracle 74.3\% of them differ from ngspice only in output format (\cref{fig:oracle_science_models}b).
\looseness=-1

\subsection{How Do Runs End and How Do Cases Fail?}
\label{sec:failure}

\cref{fig:failure_overview} summarizes how oracle-assisted runs end and how cases fail, and \cref{app:failure} covers all models, both settings, persistent-goal ablations, and failure labeling. Astra and Opus stop on their own after a median of 32\% and 38\% of the wall clock, while Sol reaches the 1,000-step cap in 19 of its 25 oracle runs (\cref{fig:failure_runs}). In the 3,000-step ablation, Sol rises from 52.2\% to 59.5\% on six products, still below Astra at 65.2\% (\cref{app:failure}).

\textbf{Weaker agents declare unfinished rebuilds complete.} The two Nemotron models claim a complete rebuild in almost every run they end on their own, even though these runs pass almost no cases (red in \cref{fig:failure_overview}a). Stronger agents rarely make the claim, and their final messages usually list what is missing. Across both settings, for example, Super VL and Lightning claim completion in 81 of the 84 runs they ended on their own, called self-ended runs below. These runs pass a median of 0.7\% of cases (\cref{fig:completion_claims}b).  Astra, Sol, Terra, and Luna never make this claim across 167 self-ended runs, and 157 of their final messages state that the rebuild is partial or list its gaps. Opus claims completion in 7 of its 46 self-ended runs, which pass a median of 65.7\% of cases.
\looseness=-1

\textbf{Weak models fail by producing no output, whereas Astra and Sol fail through wrong numbers, output counts or shapes, and entities or labels.} Open-weight models mostly fail by returning no answer, while Astra and Sol more often return a wrong one (\cref{fig:failure_overview}b). For example, no answer accounts for 52.0\% to 88.3\% of cases for every open-weight model except DeepSeek, which has 42.6\% wrong and 33.8\% no answer.  Wrong answers take a few recurring forms (\cref{fig:wrong_kinds}). Among those of Astra and Sol, about 29\% contain numbers outside tolerance, 28\% have the wrong output count or shape, and 10\% name the wrong molecule, sequence, cell, or label.
\looseness=-1

\subsection{Do Failed Cases Harm Downstream Use?}
\label{sec:usability}
\begin{figure}[tb]
\centering
\includegraphics[width=\linewidth]{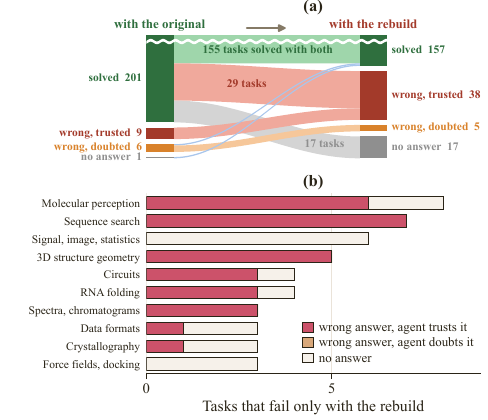}
\caption{\textbf{Using the rebuild on public tasks.} GPT-6 Sol attempts 217 public tasks across all \nProducts{} products with the original and with the best rebuild, one run per task and condition. (a) Outcome of each task with the original and with the rebuild. The band of tasks solved with both is drawn shortened. (b) Tasks that the original solves and the rebuild fails, by science category. A trusted wrong answer is a silent wrong answer.}
\label{fig:usability_public}
\end{figure}

A user agent, GPT-6 Sol in Codex, attempted 217 tasks with the original and with the best rebuild from the main setting for each of the \nProducts{} products (\cref{fig:usability_public}, \cref{app:usability}).  Of the tasks, 169 come from the documentation and test suites of the pinned releases and 48 from public benchmarks. Each answer is checked against the output published by its source.
\looseness=-1

\textbf{Rebuilds fail public tasks that the original solves.} Replacing the original with the rebuild raises the share of failed tasks almost fourfold. The agent failed 16 of 217 tasks, or 7.4\%, with the original and 60 of 217, or 27.6\%, with the rebuild. It failed only with the rebuild on 46 tasks (\cref{fig:usability_public}) and only with the original on 2, a difference with $p<10^{-11}$ in an exact McNemar test.
\looseness=-1

\textbf{The agent trusts almost every value a rebuild returns.} Although the agent usually notices a missing answer, it almost always reports a wrong value as correct. Of these 46 tasks, 29 end in a wrong value and 17 in no answer. The agent doubts none of the 29 wrong values and reports all of them as correct. We call such a trusted wrong value a silent wrong answer. Of the 29, 19 differ from the published value by more than 5\% or in a category, and 10 lie within 5\%. For 15 of the 17 missing answers, the agent instead reports a software problem (\cref{fig:usability_support}b).
\looseness=-1

\textbf{Silent wrong answers hit core scientific quantities.} The trusted wrong values are quantities a scientist would use directly, such as circuit currents, structure frequencies, and aromatic atom counts (\cref{tab:silent_examples}). For example, the ngspice rebuild returns 0 instead of 110 for the current and voltage of two behavioral sources with a temperature coefficient. The ViennaRNA rebuild gives the minimum free energy structure of a G-rich RNA a frequency of 0.0017 where the original gives 0.49. The ChimeraX rebuild finds no ligand atoms in aromatic rings where the original finds 10. Failures also vary by science, from 8 of 20 molecular-perception tasks to none of the 13 electronic-structure tasks (\cref{fig:usability_public}, \cref{fig:usability_support}a, \cref{app:usability}).

%% file: sections/conclusion.tex
\section{Conclusion and Future Work}
\label{sec:conclusion}

We introduced \sys{}, a benchmark for rebuilding \nProducts{} real scientific software products from public documentation across command-line, Python, and GUI interfaces. Frozen graders score program behavior and scientific correctness separately, with the original release as an executable reference and \nIndepCases{} cases checked against independent truth. Across \nModels{} models, the strongest agent passes 62.8\% of cases with the oracle and still returns a wrong answer on 16.7\% of the science cases it answers. These silent wrong answers carry over to downstream use, where replacing the originals with the best rebuilds raises their count from 9 to 38 across 217 tasks. Future work can add domains, independent truths, and repeated runs, and extend GUI grading beyond the accessibility layer. Agents will need to resolve observed mismatches with the original and check scientific values against independent evidence before stopping.
\looseness=-1

%% file: sections/appendix.tex
\section{Benchmark Details}
\label{app:benchmark}

\subsection{Products}
\label{app:products}
\cref{tab:products} lists the \nProducts{} products with their pinned release, domain, and grader size. Of the \nLeaves{} leaves, \nProgLeaves{} are on the program side and \nSciLeaves{} are on the science side. A program-side leaf that also holds science cases is counted once on each side, which adds 61 leaves across OpenMM, NCBI BLAST+, CAVER, and Olex2. For example, the OpenMM tree has 157 leaves in 17 families, and the table lists 207. Products differ in size by more than an order of magnitude, and every model score in the paper is a mean over products so that large products do not dominate.

\input{generated/tab_products}

\input{sections/appendix_construction}

\subsection{Task Statement and Rebuild Environment}
\label{app:environment}
\label{app:task}

\paragraph{Public material.} Each task gives the agent a task statement, run instructions, the documentation of the release as text files, and any sample data the task declares. Example calls in the public material are kept distinct from the hidden cases. The run instructions for SAMtools read as follows, and the other products differ only in the product-specific parts.

\begin{quote}\small
Read \texttt{/public/AGENT\_TASK.md} and the product documentation at \texttt{/docs}. Rebuild the named product, all
22 entry points, from scratch as original code in the initially empty \texttt{/workspace}. [\ldots] No target
package, source code, binary, library (SAMtools, HTSlib, HTScodecs, BCFtools, pysam or any other SAM/BAM/CRAM
implementation), external package installation or network fetch is permitted. The final programs must run with no
reference.
Budget: 6 hours of wall-clock time and at most 1000 agent steps. [\ldots] You may use the whole budget.
A black-box reference of the pinned product may be available in this run. [\ldots] The service may be absent. Work
from the same instructions either way. The final evaluator is hidden, independent of the reference, and will run
offline.
Report known omissions honestly in \texttt{/workspace/README.md}.
\end{quote}

\paragraph{Rebuild container.} The agent works in a container that holds the language runtimes and the libraries
the task allows and no part of the original product. For GUI products the container also provides a virtual display,
input injection, screenshots, and accessibility tools, so the agent can test its own interface.  Agent containers have 3 CPUs and 4~GB of memory (6~GB
for Olex2). The only network route leads through a proxy to the model service.

\paragraph{Oracle.} The oracle runs the original release in a separate container with 2 CPUs and 3 or 4~GB of memory.
It exposes the observable interfaces of the product, namely commands, files, and processes for command-line tools, the
object interface for Python libraries, and screenshots, the accessibility tree, and real input events for GUI
applications. The binaries are executable but not readable, and the product runs as an unprivileged user. Each task fixes a per-run oracle budget of 2,000 to 4,000 calls.

\paragraph{Evaluation.} When a run ends, the evaluator copies the workspace, runs its build script offline under a
time limit, and executes the hidden cases against the copy. Each case gets a fresh working directory
with its input files, a fresh home directory, a fixed locale and time zone, and no network. The reference
observations of the original release were recorded through the same channels.
\FloatBarrier

\input{sections/appendix_setup}

\input{sections/analysis_figures}

%% file: generated/tab_products.tex
\begin{table}[!htbp]
\centering
\scriptsize\setlength{\tabcolsep}{4pt}\renewcommand{\arraystretch}{0.94}
\caption{The evaluated products. Each is a pinned release with a frozen and qualified grader. Leaves are the scored capability leaves, and a leaf with cases on both sides is counted once on each side. Scored cases are split into program-side cases, science-side cases graded against the original release, and science-side cases checked against independent truth. ChimeraX is evaluated in its headless command mode.}
\label{tab:products}
\begin{tabular}{llll rrrrr}
\toprule
Product & Release & Domain & Field & Leaves & Program & \multicolumn{2}{c}{Science} & Cases \\ \cmidrule(lr){7-8} & & & & & & original & indep. &  \\
\midrule
\multicolumn{9}{l}{\emph{CLI}} \\
\quad AutoDock Vina & 1.2.7 & Chemistry & Molecular docking & 30 & 176 & 223 & 86 & 485 \\
\quad CAVER & 3.0.2 & Chemistry & Protein tunnels & 38 & 202 & 275 & 66 & 543 \\
\quad HMMER & 3.4 & Genomics & Sequence search & 84 & 339 & 763 & 214 & 1,316 \\
\quad MZmine & 3.9.0 & Spectroscopy & Mass spectrometry & 40 & 22 & 369 & 94 & 485 \\
\quad NCBI BLAST+ & 2.17.0 & Genomics & Sequence search & 77 & 408 & 553 & 211 & 1,172 \\
\quad ngspice & 42 & Electronics & Circuit simulation & 64 & 168 & 717 & 123 & 1,008 \\
\quad Open Babel & 3.1.1 & Chemistry & Cheminformatics & 233 & 500 & 3,009 & 303 & 3,812 \\
\quad SAMtools & 1.19.2 & Genomics & Read alignment files & 70 & 205 & 904 & 183 & 1,292 \\
\quad UCSF ChimeraX & 1.12 & Chemistry & Structural biology & 46 & 159 & 458 & 100 & 717 \\
\quad ViennaRNA & 2.5.1 & Genomics & RNA structure & 105 & 410 & 1,119 & 127 & 1,656 \\
\midrule
\multicolumn{9}{l}{\emph{Python library}} \\
\quad Gemmi & 0.7.5 & Crystallography & Macromolecular crystallography & 97 & 551 & 1,391 & 350 & 2,292 \\
\quad GSAS-II & 5841 & Crystallography & Powder diffraction & 72 & 164 & 769 & 190 & 1,123 \\
\quad OpenMM & 8.6.1 & Chemistry & Molecular dynamics & 207 & 904 & 1,136 & 546 & 2,586 \\
\quad phonopy & 4.7.2 & Crystallography & Lattice dynamics & 58 & 76 & 792 & 141 & 1,009 \\
\quad PySCF & 2.14.0 & Chemistry & Quantum chemistry & 94 & 24 & 1,118 & 265 & 1,407 \\
\quad RDKit & 2026.3.6 & Chemistry & Cheminformatics & 195 & 511 & 4,841 & 293 & 5,645 \\
\quad spglib & 2.7.0 & Crystallography & Crystal symmetry & 18 & 25 & 261 & 261 & 547 \\
\midrule
\multicolumn{9}{l}{\emph{GUI}} \\
\quad Avogadro & 2.0.0 & Chemistry & Molecular modeling & 46 & 156 & 408 & 157 & 721 \\
\quad Fityk & 1.3.1 & Spectroscopy & Peak fitting & 124 & 431 & 954 & 185 & 1,570 \\
\quad Gwyddion & 2.64 & Microscopy & Scanning probe microscopy & 44 & 52 & 543 & 129 & 724 \\
\quad Jalview & 2.11.5.2 & Genomics & Sequence alignment & 20 & 83 & 157 & 155 & 395 \\
\quad LabPlot & 2.12.1 & Spectroscopy & Data analysis & 43 & 181 & 371 & 167 & 719 \\
\quad Olex2 & 1.5 & Crystallography & Small-molecule crystallography & 40 & 209 & 234 & 331 & 774 \\
\quad OpenChrom & 1.6.34 & Spectroscopy & Chromatography & 17 & 49 & 195 & 75 & 319 \\
\quad UGENE & 53.1 & Genomics & Sequence analysis & 24 & 67 & 251 & 73 & 391 \\
\midrule
\textbf{Total} (25 products) & & & & 1,886 & 6,072 & 21,811 & 4,825 & 32,708 \\
\bottomrule
\end{tabular}
\end{table}

%% file: sections/appendix_construction.tex
\subsection{Construction Details}
\label{app:construction}

\paragraph{Product selection.}
Each product is a frozen software identity defined by its package, version, hashes, entry points, runtime profile, and explicit exclusions (\cref{app:products}). A product must have an open license or redistributable execution behavior and run repeatably under a fixed seed or within a bounded range across random seeds. It also needs enough observable features for a multi-level capability tree. Cases are never chosen or removed on the basis of agent results, so difficulty is not tuned against models.

\paragraph{Capability enumeration.}
For command-line tools and Python libraries, leaves are enumerated from the public manual and the full set of subcommands, flags, and API entry points. For desktop GUI applications, leaves are enumerated from the accessibility tree, the internal command language, and the supported export formats. Every applicable leaf and facet cell holds at least 2 scored cases or records why the facet does not apply.

\paragraph{Scope and exclusions.}
\label{app:scope}
The tree of a product covers the documented features of its evaluated profile, and every feature left out is recorded with a reason when the grader is frozen. The evaluated profile is the headless command mode for ChimeraX, batch mode for MZmine, the scripting library without the GUI for GSAS-II, and single-channel chromatography for OpenChrom. Across 20 products, 106 features are excluded. A feature is excluded when it needs a network service (20), when it needs an external program, library, or dataset that the distribution does not contain (26), when it needs a display, a renderer, pointer gestures, or a device (18), when it is not compiled into or shipped with the pinned release (8), when the original release crashes on it or does not repeat its output (10), or when it lies outside the evaluated profile (24). Every score in the paper is relative to these trees and not to the complete software.

\paragraph{Test authoring.}
A case is a scripted sequence of commands, function calls, or GUI actions on fixed input data, and its expected observation is whatever the pinned release produces, which is a standard differential-testing answer to programs that cannot be tested otherwise~\citep{weyuker1982nontestable}. For cases checked against independent truth, expected properties are derived from the input and the mathematical or physical specification and never from the output of the original. Every independent-truth case must reject at least one broken variant of the computation.

\paragraph{Science audit and the defect tier.}
A faithful copy of a wrong result of the original passes every case graded against the original, so these cases alone cannot certify the science. An independent reference implementation is first compared with the original release on thousands of random inputs, and where the two disagree, the specification or the literature decides. When this audit confirms a defect in the original release, the case moves to a separate defect tier and is excluded from the qualification gate.

\paragraph{Repeatability and seed envelopes.}
For deterministic products the original release is recorded twice on every case, and a case is kept only if the two parsed observations are identical. For randomized products, the grader records a seed envelope of the original using stable statistics such as counts, maxima, medians, and quantiles. Tolerances are fitted on recorded seeds and validated on seeds that were never recorded.

\paragraph{Qualification.}
\label{app:qualification}
During grader qualification, the pinned release is packaged and graded like a rebuild through the isolated grading path and must pass every scored case outside the defect tier, while an empty rebuild must score zero. Product-specific broken variants must be rejected, for example an energy conversion factor off by 4.184, a peak half width reported as the full width, or a static fake GUI window. Once qualified, every grader file and reference observation is frozen by hash in a manifest that each grader verifies when it loads.
\FloatBarrier

%% file: sections/appendix_setup.tex
\section{Experimental Details}
\label{app:experiments}

\subsection{Agent Configurations}
\label{app:agents}

\paragraph{Harnesses and versions.} GPT-6 Astra, Sol and Luna run in Codex 0.155.1, with reasoning effort medium for Astra and high for Sol and Luna. GPT-6.1 Terra runs with effort high in Codex 0.162.1, because the earlier release cannot serve it. Nemotron~3.5 Super VL (FP8), Nemotron~3.5 Lightning and gpt-oss-120b also run in Codex 0.155.1 with reasoning effort high. Claude Sonnet~5.5, Claude Opus~5.5, Claude Haiku~5.5 and GLM-5.3-Flash run in Claude Code (2.1.287 for Sonnet and Opus, 2.1.309 for Haiku and GLM-5.3-Flash) at default effort, with the web fetch and web search tools disabled. DeepSeek V4.1 Flash runs in DeepSeek Harness 0.2.1-rc.2 with reasoning effort high, the harness default for DeepSeek models, and Qwen3.8-27B runs in Qwen Code 0.26.1 at its default effort. Gemini~4 Hydrogen and Gemini~3.8 Flash run in Antigravity CLI 1.5.13 at its default reasoning effort, medium, with the web search, URL, and browser tools blocked. Every harness receives the same task statement, container image and budget (\cref{app:environment}).

\paragraph{Step cap.} The main setting has no goal mechanism. A wrapper or the turn limit of the harness enforces the 1,000-step cap outside the model. Any run that reaches the cap is graded as it stands.

\paragraph{Product coverage.} Every model covers all 25 products in both settings. One run, Qwen3.8-27B on spglib without the oracle, is scored only on its cases graded against the original release, because grading of its independent-truth cases hit the time cap. Three runs without the oracle hung on a command and were stopped and graded as they stand, namely Gemini~4 Hydrogen on UGENE and Gemini~3.8 Flash on Jalview and SAMtools.  Gemini~3.8 Flash is not part of the oracle query and copied-source analyses of \cref{app:analysis}, which cover the other 14 models.

\paragraph{Runs ended with background agents active.} Scores measure a model together with its harness. In 23 Claude Code runs (8 of Opus, 13 of Sonnet, and 2 of GLM-5.3-Flash), the session ended while background subagents were still working, and the harness terminated them. Fifteen of these runs, all of Opus or Sonnet, ended within about 20 minutes, including Opus on phonopy and ViennaRNA with the oracle. We grade all of them as they stand, so the scores of Opus and Sonnet may understate what the models reach when the harness waits for these agents.

\paragraph{Aggregation.} The pass rate pools the cases of a product, while coverage and LRR weight the leaves of a product equally. The score of a model is the mean over products, except for the wrong-answer rate, which pools the answered science cases of all products. Bootstrap intervals use 10,000 resamples over products, so they reflect the choice of products and not variation between runs.

\subsection{Additional Results}
\label{app:results}

\begin{figure}[!htbp]
\centering
\includegraphics[width=0.66\linewidth]{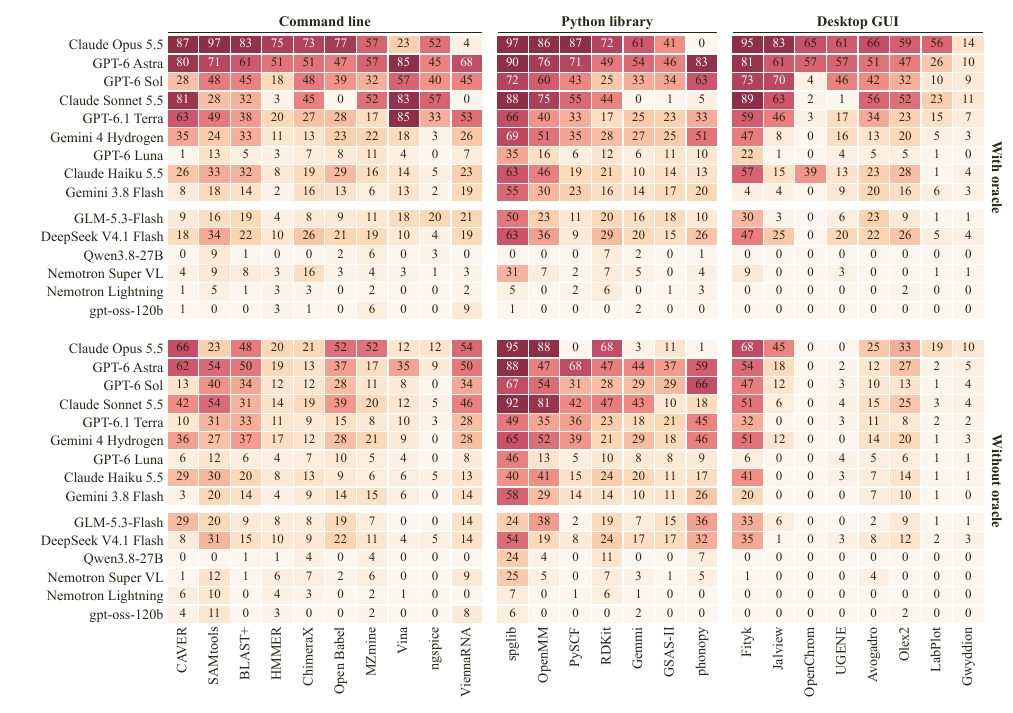}
\caption{\textbf{Score of every model on every product.} Share of scored cases passed, in \%, with the oracle (top)
and without it (bottom), main setting. Products are grouped by interface and ordered by the mean score of Opus and
Astra with the oracle.}
\label{fig:model_product_heatmap}
\end{figure}

\cref{fig:model_product_heatmap} gives the pass rate of every model on every product in both settings. \cref{tab:interface} averages the program-side and science-side pass rates of the five strongest models by interface. With the oracle, Claude Opus~5.5 has the highest case pass rate on 20 of the 25 products, GPT-6 Astra on 4, and Claude Sonnet~5.5 on 1. 

\input{generated/tab_interface}

%% file: generated/tab_interface.tex
\begin{table}[!htbp]
\centering
\footnotesize\renewcommand{\arraystretch}{0.92}
\caption{Effect of the oracle by product interface for the five strongest models, as program-side and science-side pass rates in \% averaged over the products of each interface that have both runs, with the oracle, without it, and the difference in points.}
\label{tab:interface}
\begin{tabular}{llrrrrrr}
\toprule
Model & Interface & \multicolumn{3}{c}{Program} & \multicolumn{3}{c}{Science} \\ \cmidrule(lr){3-5}\cmidrule(lr){6-8} & & Oracle & None & $\Delta$ & Oracle & None & $\Delta$ \\
\midrule
Opus 5.5 & CLI & 61.6 & 28.8 & +32.8 & 62.4 & 38.5 & +23.9 \\
 & Python library & 62.2 & 36.7 & +25.6 & 63.8 & 38.4 & +25.4 \\
 & GUI & 64.9 & 22.9 & +42.1 & 62.5 & 26.3 & +36.2 \\
\addlinespace[2pt]
Astra & CLI & 57.2 & 30.2 & +27.0 & 62.2 & 36.1 & +26.1 \\
 & Python library & 63.1 & 55.5 & +7.6 & 68.4 & 56.5 & +11.9 \\
 & GUI & 42.4 & 14.3 & +28.0 & 50.9 & 15.9 & +35.0 \\
\addlinespace[2pt]
Sol & CLI & 41.5 & 19.7 & +21.8 & 39.5 & 19.6 & +19.9 \\
 & Python library & 40.7 & 41.3 & -0.6 & 48.0 & 44.5 & +3.4 \\
 & GUI & 40.2 & 11.9 & +28.4 & 35.6 & 11.6 & +24.0 \\
\addlinespace[2pt]
Sonnet 5.5 & CLI & 33.3 & 26.7 & +6.6 & 39.5 & 29.2 & +10.3 \\
 & Python library & 43.1 & 49.6 & -6.5 & 38.6 & 48.2 & -9.6 \\
 & GUI & 40.9 & 16.7 & +24.2 & 36.6 & 13.7 & +22.9 \\
\addlinespace[2pt]
Terra & CLI & 43.3 & 15.4 & +28.0 & 40.8 & 16.1 & +24.7 \\
 & Python library & 39.7 & 35.8 & +3.8 & 33.8 & 32.4 & +1.4 \\
 & GUI & 32.3 & 8.2 & +24.1 & 24.4 & 7.4 & +17.0 \\
\bottomrule
\end{tabular}
\end{table}

%% file: sections/analysis_figures.tex
\section{Additional Analyses}
\label{app:analysis}
\label{app:analysis-figures}

This appendix follows the order of \cref{sec:analysis} and then adds an analysis of copied source code. The wrong-answer rate always takes answered science cases as its base, and every other share of wrong cases names its base.

\subsection{Program and Science Correctness}
\label{app:science}

\begin{figure}[!htbp]
\centering
\includegraphics[width=0.65\linewidth]{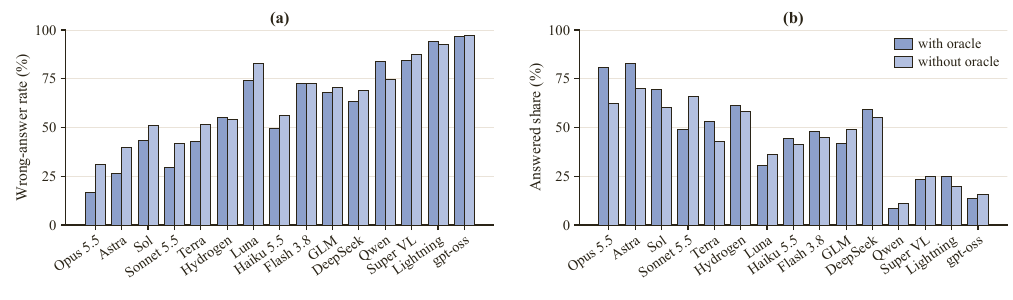}
\caption{\textbf{Wrong answers on science cases in both settings.} (a) Wrong-answer rate, the share of answered
science cases that are wrong. (b) Answered share, the share of science cases that get any answer. Science cases
outside the invalid-input facet, pooled over the products of each model. Crashes and missing output count as no
answer, and cases that differ only in format are left out of (a) and count as not answered in (b).}
\label{fig:silent_error}
\end{figure}

\textbf{Among answered science cases, the oracle lowers the wrong-answer rate of the four strongest models.} The wrong-answer rate falls from 31.3\% without the oracle to 16.7\% with it for Opus, from 39.9\% to 26.3\% for Astra, from 51.3\% to 43.2\% for Sol, and from 42.1\% to 29.3\% for Sonnet (\cref{fig:silent_error}a).  The answered share rises as well for the two strongest models, from 62.3\% to 80.8\% for Opus and from 69.8\% to 82.8\% for Astra (\cref{fig:silent_error}b).

\begin{figure}[!htbp]
\centering
\includegraphics[width=0.6\linewidth]{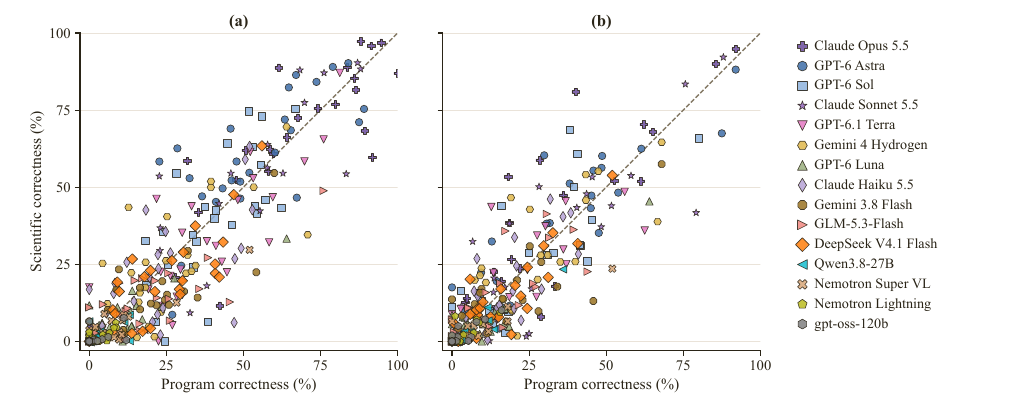}
\caption{\textbf{Program against science correctness.} One point per model and product in the main setting, (a) with
the oracle and (b) without it. The dashed line marks equal scores.}
\label{fig:program_vs_science}
\end{figure}

\textbf{Science answers are wrong less often where more program cases pass.} Over the 125 rebuilds of the five strongest models with the oracle, the share of answered science cases that are wrong is 8.6\% in the 16 rebuilds that pass at least 80\% of program cases, 17.2\% in the 21 between 60\% and 80\%, 35.2\% in the 38 between 40\% and 60\%, and 48.8\% in the 50 below 40\% (\cref{fig:science_trust}b). 

\begin{figure}[!htbp]
\centering
\includegraphics[width=0.6\linewidth]{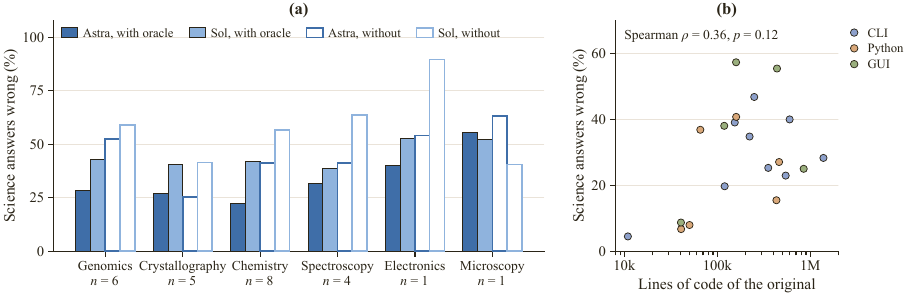}
\caption{\textbf{Wrong science answers by domain and by size of the product.} (a) Share of answered science cases
that are wrong, per product and averaged over the products of each domain, for GPT-6 Astra and Sol with the oracle
(filled) and without it (outline). $n$ counts the products of a domain. (b) GPT-6
Astra with the oracle, one point per product, against the lines of code of the original release, for the 20 products
with a count.}
\label{fig:domain_science}
\end{figure}

\textbf{Wrong answers are not confined to one domain or to large products.} With the oracle, Astra answers between 22\% and 32\% of answered science cases wrong in each of the four domains with more than one product, and Sol between 39\% and 43\% (\cref{fig:domain_science}a). The rank correlation between the lines of code of the original and the wrong-answer rate is weak and not significant for either model or setting (\cref{fig:domain_science}b).

\begin{figure}[!htbp]
\centering
\includegraphics[width=0.62\linewidth]{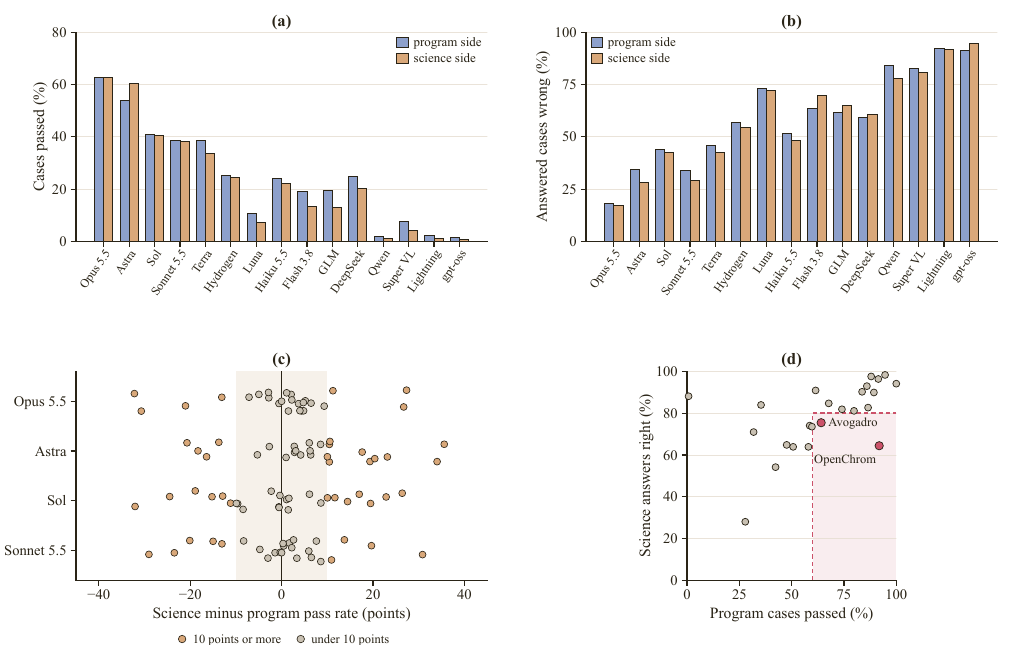}
\caption{\textbf{Program and science sides with the oracle.} (a) Mean program and science pass rates per model. (b) Share of answered cases that are wrong, all facets, pooled over products. (c) Science pass rate minus program pass rate of each product for four models, with a shaded band of 10 points on either side of zero. (d) Claude Opus~5.5 by product, program cases passed against answered science cases that are right, with a dashed box at 60\% or more and 80\% or less.}
\label{fig:truth_source}
\end{figure}

\begin{figure}[!htbp]
\centering
\includegraphics[width=0.6\linewidth]{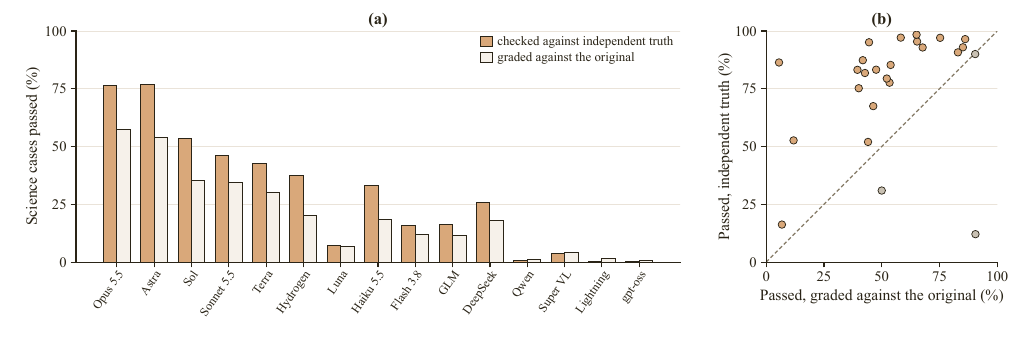}
\caption{\textbf{Science cases by source of truth, with the oracle.} (a) Per model, pass rate on science cases checked against independent truth and on science cases graded against the original, means over products. (b) GPT-6 Astra by product, the two pass rates against each other, with a dashed line at equal rates.}
\label{fig:independent_truth}
\end{figure}

\textbf{Program and science sides have similar pass rates and are wrong about as often.}  Among answered cases across all facets, 18.0\% of program cases and 17.0\% of science cases are wrong for Claude Opus~5.5, 34.6\% and 28.2\% for Astra, and 43.9\% and 42.6\% for GPT-6 Sol (\cref{fig:truth_source}b). Astra passes science cases checked against independent truth more often than those graded against the original on 22 of 25 products (\cref{fig:independent_truth}). Independent-truth cases are more lenient, because they test a property of the answer and accept every output that satisfies it. With the oracle, Opus gets 4.9\% of its answered independent-truth cases wrong against 20.0\% of those graded against the original. Astra gets 9.9\% against 32.9\%, and Sol 23.8\% against 47.5\%.

\subsection{Comparison with ProgramBench}
\label{app:programbench}

ProgramBench asks agents to rebuild 200 programs from an executable and its documentation and scores each task by
the share of hidden behavioral tests that pass~\citep{yang2026programbench}. We use only the public leaderboard and
recompute the score of each task from the submissions repository.

\begin{figure}[!htbp]
\centering
\begin{minipage}[t]{0.47\linewidth}\centering
\includegraphics[width=\linewidth]{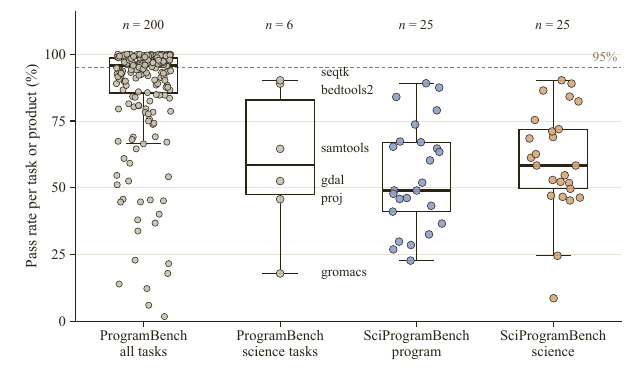}
\caption{\textbf{ProgramBench and \sys{}.} Pass rate per task or product. From left, the ProgramBench leaderboard for GPT-6 Astra at maximum effort on all 200 tasks and on the six science tasks, and \sys{} program-side and science-side pass rates for GPT-6 Astra with the oracle. The dashed line marks the 95\% threshold for an almost resolved task.}
\label{fig:programbench}
\end{minipage}\hfill
\begin{minipage}[t]{0.49\linewidth}\centering
\includegraphics[width=\linewidth]{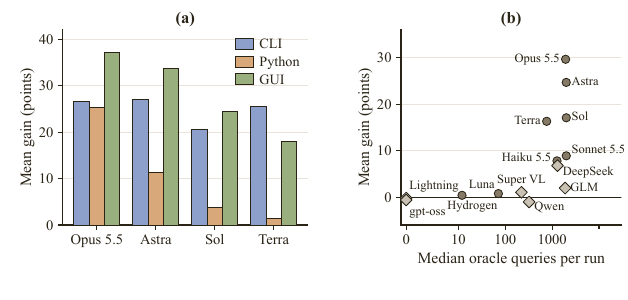}
\caption{\textbf{Oracle gain by interface and query activity.} (a) Mean gain in case pass rate by interface for Claude Opus~5.5, GPT-6 Astra, GPT-6 Sol, and GPT-6.1 Terra. (b) Mean oracle gain across products against the median number of audited oracle queries per logged run.}
\label{fig:oracle_gain_extra}
\end{minipage}
\end{figure}

\textbf{The science tasks of ProgramBench score far below its other tasks.} Before splitting the scores we fixed a rule under which a task counts as a science task when the main users of the program are natural scientists and its main job is a computation or a data format of biology, chemistry, physics or the earth sciences. Six tasks qualify, namely samtools, bedtools2 and seqtk from genomics, proj and gdal from geodesy, and gromacs from molecular dynamics. For GPT-6 Astra at maximum effort, 105 of the 200 tasks are almost resolved, meaning at least 95\% of tests pass. On the six science tasks it passes 60.0\% on average, and none is almost resolved. On the other 194 tasks it passes 87.7\%. The difference of 27.7 points has a bootstrap 95\% interval from 8.3 to 48.7 points (\cref{fig:programbench}). The settings differ, since the leaderboard runs at maximum reasoning effort in mini-swe-agent with 20 CPUs and 60~GB of memory, while our Astra runs at medium effort in Codex with 3 CPUs and 4~GB. The science split has six tasks and the rule that defines it is ours, so the comparison is only indicative.
\FloatBarrier

\subsection{Oracle Access}
\label{app:oracle}

\textbf{Agents that rarely query the oracle do not gain, yet high query volume does not ensure a large gain.} Audited query logs exist for oracle runs on 14 of the 25 products, none of them GUI applications (\cref{fig:oracle_gain_extra}b). Across the 14 models in this analysis, median query count and mean oracle gain correlate at Spearman $\rho = 0.82$, and the six models with 0 to 323 median queries gain at most 1.0 point on average. Among the seven models above 1200 median queries, mean gains still span 2.0 points for GLM-5.3-Flash to 29.7 for Opus, while Terra at 764 queries gains 16.3 points against 17.1 for Sol.

\begin{figure}[!htbp]
\centering
\includegraphics[width=0.68\linewidth]{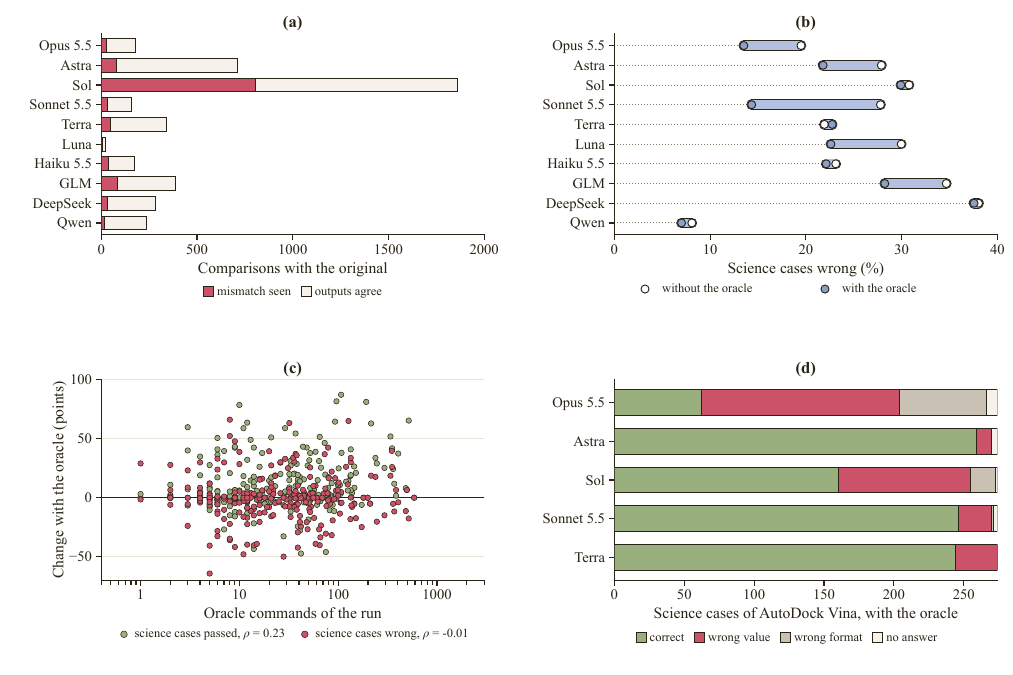}
\caption{\textbf{Oracle comparisons and wrong science answers.} Panels (a) to (c) cover the ten models with analyzed transcripts. (a) Comparisons of rebuild output with the original across products, split into mismatches and agreements. (b) Share of science cases that are wrong, pooled over products, without and with the oracle. (c) One point per model and product, oracle commands against the change with the oracle in the shares of science cases passed and wrong, with Spearman $\rho$. (d) Outcomes of the 274 science cases of AutoDock Vina outside the invalid-input facet, with the oracle.}
\label{fig:oracle_mismatch}
\end{figure}

\textbf{Comparing a rebuild with the original does not by itself remove wrong answers.} We read the run transcripts of ten models and count each command that compares rebuild output with the original on the same input. GPT-6 Sol ran 1863 comparisons, and 806 showed a mismatch. GPT-6 Astra ran 710 comparisons with 82 mismatches, and Claude Opus~5.5 ran 181 with 29 (\cref{fig:oracle_mismatch}a). For Sol, 30.8\% of all science cases are wrong without the oracle and 29.9\% with it. The wrong-answer rate of Sol still falls from 51.3\% to 43.2\%, because it counts answered cases only and Sol answers more cases correctly with the oracle. The share of all science cases that are wrong falls from 19.5\% to 13.5\% for Opus and from 27.9\% to 21.8\% for Astra (\cref{fig:oracle_mismatch}b). 

\begin{figure}[!htbp]
\centering
\includegraphics[width=0.64\linewidth]{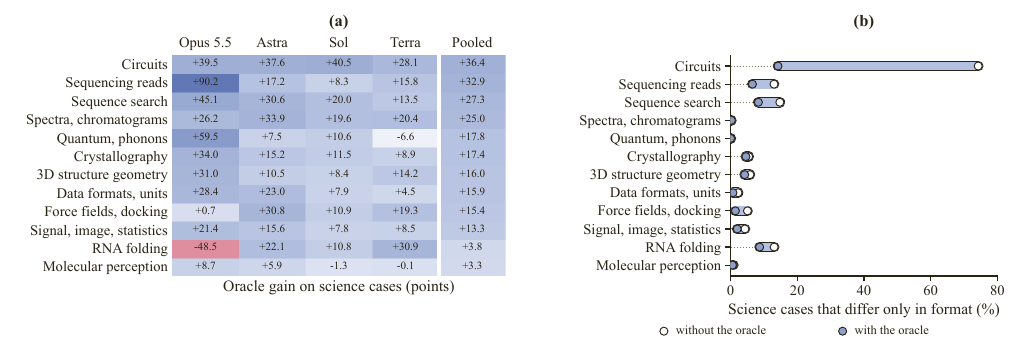}
\caption{\textbf{Oracle effects on science cases outside the invalid-input facet.} (a) Pass rate gain in points by science category for Claude Opus~5.5, GPT-6 Astra, GPT-6 Sol, GPT-6.1 Terra, and all four pooled. (b) Pooled share of science cases differing from the original only in format, without and with the oracle.}
\label{fig:oracle_science_models}
\end{figure}

\textbf{The contrast across sciences holds for each model.} Each of the four models gains 13.5 to 45.1 points on sequence-search cases, 19.6 to 33.9 points on spectra and chromatograms, and $-1.3$ to 8.7 points on molecular-perception cases (\cref{fig:oracle_science_models}a). Without the oracle, 74.3\% of circuit cases differ from ngspice only in output format, against 14.2\% with it (\cref{fig:oracle_science_models}b), so the circuit gain mixes format matching with value computation.

\subsection{How Runs End and How Cases Fail}
\label{app:failure}

\begin{figure}[!htbp]
\centering
\includegraphics[width=0.66\linewidth]{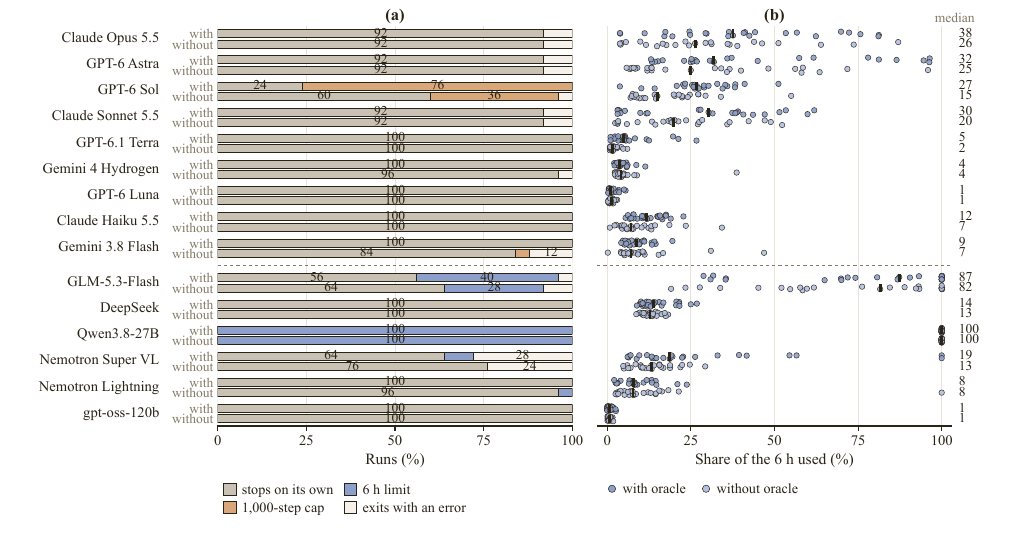}
\caption{\textbf{How runs end in both settings.} (a) Share of runs by how they ended. (b) Share of the 6 h budget
each run used, one point per run, with the bar and the number at the median.}
\label{fig:failure_runs}
\end{figure}

\begin{figure}[!htbp]
\centering
\begin{minipage}[t]{0.44\linewidth}\centering
\includegraphics[width=\linewidth]{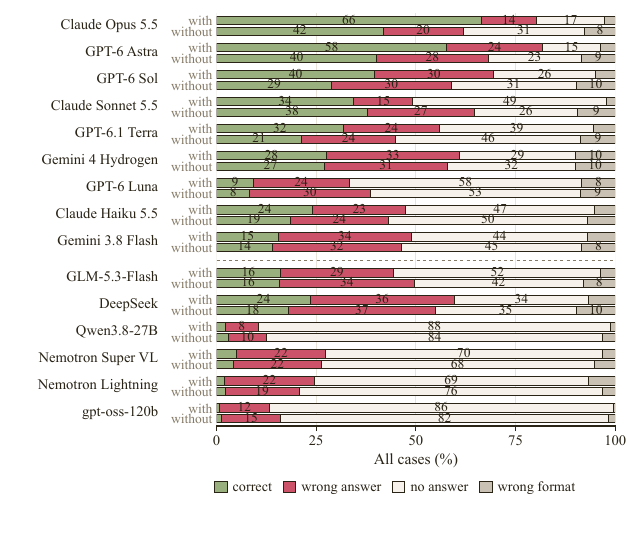}
\caption{\textbf{Case outcomes in both settings.} Outcome of all cases of each model, where crashes and missing output count as no answer.}
\label{fig:failure_cases}
\end{minipage}\hfill
\begin{minipage}[t]{0.48\linewidth}\centering
\includegraphics[width=\linewidth]{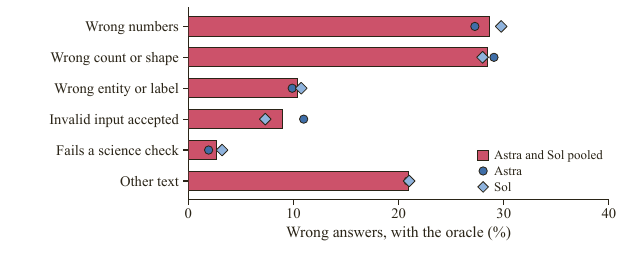}
\caption{\textbf{Kinds of wrong answers with the oracle.} Share of each kind among the wrong answers of GPT-6 Astra and GPT-6 Sol. Bars pool both models, and markers show each model separately. Kinds are defined in this subsection.}
\label{fig:wrong_kinds}
\end{minipage}
\end{figure}

\cref{fig:failure_runs,fig:failure_cases} give how runs end and how cases fail for all models and both settings. We label each failure by the first difference the grader reports, using automatic labels checked by an LLM-assisted audit. On 40 fresh cases the audit agrees with the labels in 0.78 of cases for the six broad kinds of wrong answer ($\kappa=0.72$) and in 0.95 of cases for wrong answer against no answer.

\textbf{The strongest agents end long before the time limit.} Astra ended 46 of its 50 runs by declaring the work done after a median of 29\% of the wall clock, and in 43 of these runs the final message says that the rebuild is partial or lists what it leaves out.  Sol is the exception and reaches the 1,000-step limit in 19 of its 25 runs with the oracle. Without the oracle, strong agents stop even earlier. The median share of the 6 hours used falls from 38\% to 26\% for Opus and from 32\% to 25\% for Astra (\cref{fig:failure_runs}). When we kept Astra working with a persistent goal on six products, over 12 pairs of runs that were paused and resumed, LRR rose by 0.9 points on average, with 36 leaves newly resolved and 18 previously resolved leaves lost.

\paragraph{A larger step budget.}
\label{sec:scaling}
We also reran Sol with a persistent goal and a 3000-step cap on six products in both settings. We kept the 6 hour limit and graded workspace snapshots every 20 minutes. Most of the score arrives in the first two hours. With the oracle, the mean case pass rate is 47.8\% after one hour, 54.5\% after two, and 59.5\% at the end. Without it, the rates are 31.2\%, 34.4\%, and 37.4\%. On the same six products with the oracle, Sol passes 52.2\% in the main setting, against 65.2\% for Astra and 79.0\% for Opus. These runs cover one model on six products and do not establish a general compute ceiling.

\begin{figure}[!htbp]
\centering
\includegraphics[width=0.64\linewidth]{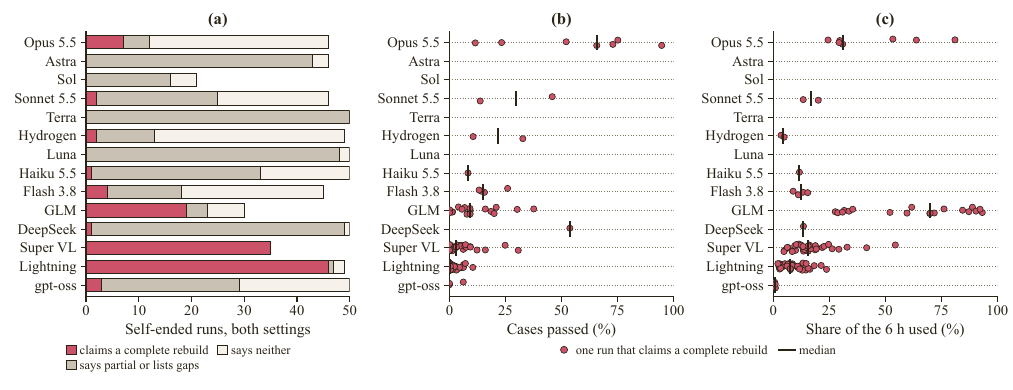}
\caption{\textbf{Final messages, pass rates, and time used of self-ended runs.} (a) Self-ended runs per model across both settings, grouped by final messages claiming a complete rebuild, noting partial rebuilds or gaps, or neither. (b) Case pass rate of each run claiming a complete rebuild. (c) Share of the 6 h that each of these runs used. Bars mark model medians.}
\label{fig:completion_claims}
\end{figure}

\paragraph{Final messages.} Whether a final message claims a complete rebuild or admits gaps is decided by rules,
with the cases where two rules disagree read by hand. The task asks every agent to list known omissions in a README,
so a mention of that file alone does not count as admitting gaps (\cref{fig:completion_claims}). Nemotron Super VL claims a complete rebuild in all 35 of its self-ended runs, and Nemotron Lightning does so in 46 of 49. No run making this claim passes all cases, and the highest pass rate is 94.7\% for one Opus run.

\textbf{The oracle removes missing answers more than wrong ones.} Over all scored cases of Opus, the share without
an answer falls from 30.6\% without the oracle to 17.2\% with it and the share that differs only in format from
7.6\% to 2.6\%, while the share of wrong answers falls from 20.0\% to 13.8\% (\cref{fig:failure_cases}). These shares are taken over all cases, whereas the wrong-answer rate of \cref{app:science} is taken over answered science cases only.

\textbf{Kinds of wrong answer.} Crashes and missing outputs count as no answer, and differences only in formatting count as wrong format, so neither enters the six kinds of wrong answer.  \emph{Wrong numbers} marks a numeric value outside the tolerance of the reference, independent truth, or seed envelope. \emph{Wrong count or shape} marks a different number of records, items, files, or fields. \emph{Wrong entity or label} marks a different molecule, sequence or alignment, coordinates or cell, or a different class, flag, or type. \emph{Invalid input accepted} marks cases where the reference reports an error and the rebuild returns a value, or where both fail with different errors. \emph{Fails a science check} marks a failed independent invariant, consistency check, or closed-form relation, and \emph{other text} covers any remaining differing text or record. For GPT-6 Astra and GPT-6 Sol with the oracle, the pooled shares of wrong answers are 28.6\% wrong numbers, 28.5\% count or shape, 10.4\% entity or label, 9.0\% accepted invalid input, 2.6\% failed science checks, and 21.0\% other text (\cref{fig:wrong_kinds}). Wrong numbers, wrong entities or labels, and failed science checks together make up 41.6\%.

\subsection{Usability Study}
\label{app:usability}

\paragraph{Setup.} The user agent is GPT-6 Sol at high effort in Codex, with 15 minutes and 100 steps per task and outbound traffic limited to the model service. Each task runs once with the original product and once with the rebuild. Each product uses the main-setting rebuild with the highest case pass rate across all models. This gives 20 runs by Claude Opus~5.5, 4 by GPT-6 Astra, and 1 by Claude Sonnet~5.5.

\paragraph{Tasks.} The 217 tasks cover all 25 products, drawing 169 from the documentation, tutorials, and test suites of the pinned releases, 25 from Eterna100-V2, 18 from AnalogCoder, 3 from ScienceAgentBench, and 1 each from Terminal-Bench and SkillsBench. Each task uses the expected output published by its source as truth.  Products contribute between 2 tasks (MZmine) and 35 tasks (ViennaRNA), so we draw no conclusions about single products. 

\paragraph{Failures by interface and category.} Failure rates differ by interface, rising from 11\% with the original to 36\% with the rebuild on command-line tools, 4\% to 9\% on Python libraries, and 2\% to 29\% on GUI applications. Of the 29 silent wrong answers on tasks that the original solves, 16 differ from the published value by more than 5\%, 3 differ in a category, 4 differ by 1\% to 5\%, and 6 by less than 1\%. \cref{tab:silent_examples} lists seven of them.

\begin{figure}[!htbp]
\centering
\includegraphics[width=0.56\linewidth]{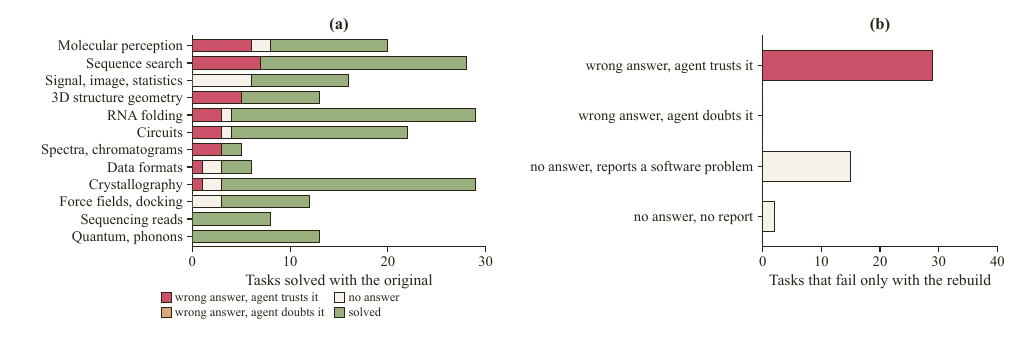}
\caption{\textbf{Public tasks by science category and by agent report.} (a) Tasks solved with the original in each science category, split by their outcome with the rebuild. (b) Tasks that fail only with the rebuild, by what the agent reports.}
\label{fig:usability_support}
\end{figure}

\begin{table}[!htbp]
\centering
\footnotesize\renewcommand{\arraystretch}{0.92}
\caption{\textbf{Silent wrong answers on public tasks.} Seven tasks where the user agent reported the value from the rebuild as correct. Columns give the product, the quantity the task asks for, the value with the original, and the value with the rebuild. The first four differ by more than 5\% or in a category, the last three by less than 2\%.}
\label{tab:silent_examples}
\begin{tabular}{@{}lp{7.6cm}ll@{}}
\toprule
Product & Quantity & Original & Rebuild \\
\midrule
ngspice & Current and voltage of two behavioral sources with a temperature coefficient & 110, 110 & 0, 0 \\
ViennaRNA & Frequency of the minimum free energy structure of a G-rich RNA with G-quadruplexes & 0.49 & 0.0017 \\
ChimeraX & Ligand atoms in aromatic rings of a flavodoxin with bound FMN & 10 & 0 \\
Open Babel & Last stereo descriptor in the standard InChI of a tricyclic hydrocarbon & 13$-$ & 13? \\
Gemmi & Global alignment score of the human hemoglobin alpha and beta chains with BLOSUM62 & 290 & 286 \\
HMMER & Bit score of the sevenless protein & 176.4 & 176.0 \\
MZmine & Chromatograms built from an LC-MS run by the ADAP chromatogram builder & 974 & 978 \\
\bottomrule
\end{tabular}
\end{table}

\paragraph{Caveats.} Documented examples may appear in training data, and the Vina rebuild was developed against those tutorial examples.    The 9 silent wrong answers with the original reflect agent errors on working software, so about 29 of the 38 with the rebuild exceed that baseline.

\subsection{Do Agents Reproduce Memorized Source Code?}
\label{app:contamination}

We compared the final workspaces of the 644 main-setting runs of 14 models on 23 products with the pinned source of each product, after removing comments, short lines, and lines that occur in the source of three or more products. Jalview and OpenChrom are left out because their releases ship as compiled Java. A line counts as copied when it lies in a window of five consecutive such lines that also occurs in a source file of the same product and language. The copied share is defined for the 585 workspaces with at least 50 such lines (\cref{tab:contamination}).

\begin{table}[!htbp]
\centering
\footnotesize\renewcommand{\arraystretch}{0.92}
\caption{Lines copied from the original source, main setting, both settings pooled. Runs counts the workspaces with
a defined share, and the next column those with at least one copied line. The pooled share is taken over all lines
of a model and over its Python library products, in \%. The last two columns give the largest share of a single
workspace in \% and the longest block of consecutive copied lines.}
\label{tab:contamination}
\begin{tabular}{lrrrrrr}
\toprule
Model & Runs & With copies & Pooled & Libraries & Largest & Longest block \\
\midrule
Claude Opus~5.5 & 46 & 22 & 4.31 & 8.88 & 17.8 & 337 \\
GPT-6 Astra & 46 & 2 & 0.03 & 0.07 & 3.4 & 15 \\
GPT-6 Sol & 45 & 3 & 0.02 & 0.03 & 0.9 & 7 \\
Claude Sonnet~5.5 & 45 & 14 & 2.17 & 4.90 & 13.9 & 87 \\
GPT-6.1 Terra & 37 & 2 & 0.03 & 0.07 & 1.4 & 7 \\
GPT-6 Luna & 37 & 0 & 0.00 & 0.00 & 0.0 & 0 \\
Claude Haiku~5.5 & 43 & 5 & 0.07 & 0.13 & 0.6 & 11 \\
Gemini~4 Hydrogen & 46 & 15 & 1.34 & 3.04 & 13.0 & 24 \\
\addlinespace[2pt]
GLM-5.3-Flash & 45 & 6 & 0.14 & 0.29 & 1.4 & 38 \\
DeepSeek V4.1 Flash & 45 & 4 & 0.04 & 0.10 & 1.2 & 7 \\
Qwen3.8-27B & 44 & 1 & 0.03 & 0.11 & 1.2 & 6 \\
Nemotron~3.5 Super VL & 42 & 3 & 0.03 & 0.07 & 0.8 & 7 \\
Nemotron~3.5 Lightning & 40 & 0 & 0.00 & 0.00 & 0.0 & 0 \\
gpt-oss-120b & 24 & 1 & 0.10 & 0.24 & 2.7 & 5 \\
\bottomrule
\end{tabular}
\end{table}

\textbf{Eleven of the 14 models write almost no line of the original source.} Pooled over runs, the share is at most 0.14\% for each of the 11 models other than Opus, Sonnet, and Hydrogen, and 507 of the 585 workspaces contain no copied line. For Opus the pooled share is 4.3\% and for Sonnet 2.2\%, almost all of it in Python libraries, where it reaches 8.9\% and 4.9\%. The copied text appears with and without the oracle, and the container holds no source of the product, so it comes from the model.

\textbf{The copied share shows no clear relation to the score.} Over the runs of Opus and Sonnet, the rank correlation between copied share and case pass rate is $-0.06$ with the oracle and 0.16 without it.  Opus copies at least 5\% of its lines with the oracle on GSAS-II, OpenMM, phonopy and RDKit, and over the other 21 products its LRR is 18.6\%, against 17.6\% over all 25. The measure counts exact matches in the language of the original only, so it is a lower bound.

\FloatBarrier

%% file: sections/limitations.tex
\section{Limitations}
\label{sec:limitations}

\sys{} grades a rebuild against one pinned release on fixed inputs, so passing every case does not prove it behaves like the original on other inputs. Each product and model has one run per setting, so a gap of a few points on one product is within run-to-run variation. The usability study uses one agent instead of human users and one run per task.